%% file: main.tex
\documentclass[runningheads]{llncs}

\usepackage{newtxtext}       %
\usepackage[varvw]{newtxmath}       

\AtBeginDocument{%
  }

\usepackage{stmaryrd}
\usepackage{thmtools} 

\usepackage{doi}
\usepackage{cleveref}

\usepackage[section]{placeins} 

\usepackage[ruled,vlined,linesnumbered]{algorithm2e}
\newcommand{\upsc}[1]{\textup{\textsc{#1}}}
\SetFuncSty{upsc}       
\SetProcNameSty{upsc}   

\usepackage{subcaption}

\usepackage{tikz}
\usepackage{pgfplots}
\usetikzlibrary{arrows,automata,positioning,calc}

\usepackage{syntax}
\usepackage{listings}
\usepackage{xcolor}

\input{macros}

\begin{document}

\title{Inductive Generalization for Symbolic Attractor Computation (Full Version)}



\author{Benedikt Maderbacher\orcidID{0000-0002-5834-352X} \and Rayna Dimitrova\orcidID{0009-0006-2494-8690} }
\institute{
  CISPA Helmholtz Center for Information Security, Saarbrücken, Germany\\
  \email{\{benedikt.maderbacher, dimitrova\}@cispa.de}
}

\maketitle

\begin{abstract}
Infinite-state games are a fundamental model for the synthesis of reactive systems over unbounded data. Symbolic methods for solving them rely on attractor computations, which need not terminate.
We propose an approach that computes attractors by generalizing sequences of steps of the iterative fixpoint computation. Our method infers a parametric pattern from these steps, checks by bounded game solving that the  player can enforce progress along it, and then adds the resulting infinite set of states to the attractor at once. Generalization results can be composed, which enables the computation of attractors that require more elaborate strategies in the presence of nested loops. We implemented our approach for games with integer and Boolean variables. Our experimental evaluation shows that these techniques solve benchmarks that are out of reach for existing tools, while remaining competitive on existing benchmarks.
\end{abstract}

\section{Introduction}\label{sec:intro}
\input{intro}

\section{Symbolic Game Solving and Attractor Computation}\label{sec:prelim}
\input{symbolic-attr}

\section{Inductive Generalization for Symbolic Game Solving}\label{sec:gen-usage}
\input{gen-usage}

\section{Computing Generalizations for Linear Integer Arithmetic}\label{sec:gen-compute}
\input{gen-computation}

\section{Implementation and Experimental Evaluation}\label{sec:experiments}
\input{experiments}

\paragraph{Conclusion}\label{sec:conclusion}
\input{conclusion}

\begin{credits}
\subsubsection{\ackname} Funded by the European Union. This work was supported by the European Research Council (ERC)
Grant SyReP (No. 101232236). Views and opinions expressed are however those of the authors only
and do not necessarily reflect those of the European Union or the European Research Council Executive Agency. 
Neither the European Union nor the granting authority can be held responsible for them.
\end{credits}
  
\bibliographystyle{splncs04}
\bibliography{references}

\appendix

\newpage
\section{Choosing Slices for Generalization}\label{app:choosing-slices}
\input{appendix-slices}

\newpage
\section{Proofs from \Cref{sec:gen-usage}}
\label{app:proofs-sec-3}
\input{appendix-proofs-sec-3}

\newpage
\section{Proof for \Cref{sec:gen-compute}}
\label{app:proof-sec-4}
\input{appendix-proof-sec-4}

\newpage
\section{Synthesis of Sub-Programs for Inductive Generalization}\label{app:gen-synthesis}
\input{appendix-synthesis}

\end{document}

%% file: macros.tex
\newenvironment{excont}[1]
  {\begin{trivlist}\item[\hskip\labelsep\itshape Example~\ref{#1} (continued).]}
  {\end{trivlist}}
  
\newcommand{\issy}{\texttt{Issy}}
\newcommand{\sweap}{\texttt{sweap}}
\newcommand{\muval}{\texttt{MuVal}}

\newcommand{\genissy}{\texttt{Gen-Issy}}
\newcommand{\genissyAccel}{\texttt{Gen-Issy + accel.}}
\newcommand{\genissyNoGen}{\texttt{Gen-Issy no gen.}}
\newcommand{\genissyNoNest}{\texttt{Gen-Issy no nest.}}

\newcommand{\Nat}{\ensuremath{\mathbb{N}}}
\newcommand{\PosNat}{\ensuremath{\mathbb{N}_{>0}}}

\newcommand{\sema}[1]{\llbracket #1 \rrbracket}
\newcommand{\semaT}[1]{\llbracket #1 \rrbracket_{\mathcal T}}

\newcommand{\values}{\ensuremath{\mathcal{V}}}

\newcommand{\vars}{\ensuremath{\mathit{Vars}}}

\newcommand{\ineqTerms}{\ensuremath{C}}
\newcommand{\ineqTerm}{\ensuremath{c}}
\newcommand{\polynomialTerm}{\ensuremath{q}}

\newcommand{\syn}[1]{\ulcorner #1 \urcorner}
\newcommand{\splice}[1]{\langle#1\rangle}

\newcommand{\assignment}{\ensuremath{\nu}}
\newcommand{\assignments}[1]{\ensuremath{\mathit{Assignments}}(#1)}

\newcommand{\assmt}[1]{\mathbf{#1}}

\newcommand{\FOL}[1]{\ensuremath{\mathit{FOL}}(#1)}
\newcommand{\FOLX}{\ensuremath{\mathit{FOL}}}
\newcommand{\QF}[1]{\ensuremath{\mathit{QF}}(#1)}
\newcommand{\QFX}{\ensuremath{\mathit{QF}}}

\newcommand{\FOLentailsT}[1]{\ensuremath{\models_{#1}}}

\newcommand{\atoms}{\ensuremath{\mathsf{Atoms}}}

\newcommand{\str}[2]{\mathit{Strat}_{#1}(#2)}

\newcommand{\plays}{\mathit{Plays}}

\newcommand{\sys}{\ensuremath{\mathit{Sys}}}
\newcommand{\env}{\ensuremath{\mathit{Env}}}

\newcommand{\symgame}{\mathcal{G}}
\newcommand{\dom}{\ensuremath{\mathit{dom}}}
\newcommand{\Loc}{\mathit{L}}
\newcommand{\linit}{l_{\mathit{init}}}

\newcommand{\progvars}{\ensuremath{\mathbb{X}}}
\newcommand{\inputs}{\ensuremath{\mathbb{I}}}

\newcommand{\validinput}{\mathit{ValidIn}}
\newcommand{\validtrans}{\mathit{ValidTr}}

\newcommand{\states}{\ensuremath{\mathcal{S}}}
\newcommand{\symstates}{\ensuremath{\mathcal{D}}}

\newcommand{\cpresys}{\ensuremath{\mathit{CPre}_\mathit{Sys}}}

\newcommand{\cpre}[2]{\ensuremath{\mathit{CPre}_{#1}(#2)}}
\newcommand{\cpreX}[1]{\ensuremath{\mathit{CPre}_{#1}}}

\newcommand{\attr}[2]{\ensuremath{\mathit{Attr}_{#1}(#2)}}

\newcommand{\attrN}[3]{\ensuremath{\mathit{Attr}_{#1}^{#2}(#3)}}
\newcommand{\sattrN}[3]{\ensuremath{\mathit{SymAttr}_{#1}^{#2}(#3)}}

\newcommand{\macro}{\ensuremath{\mu}}

\newcommand{\macroNestingIdx}{\ensuremath{n}}
\newcommand{\mpreX}[1]{\ensuremath{\mathit{MPre}_{#1}}}
\newcommand{\macros}{\ensuremath{M}}

\newcommand{\extgame}{\ensuremath{\mathsf{Extend}}}

\newcommand{\qelim}{\mathsf{QElim}}

\newcommand{\paramvar}{\ensuremath{t}}
\newcommand{\paramvars}{\ensuremath{T}}

\newcommand{\paramf}{\theta}
\newcommand{\genf}{\Gamma}
\newcommand{\lowerf}{\Lambda}

\newcommand{\slices}{\ensuremath{\mathsf{Slices}}}
\newcommand{\gencex}{\ensuremath{\mathsf{GenCex}}}

\newcommand{\paramgen}{\textsc{ParamGen}}
\newcommand{\boundedgen}{\textsc{BoundedGen}}
\newcommand{\computegencex}{\textsc{ComputeGenCex}}

\SetKw{Continue}{continue}

%% file: intro.tex
Reactive synthesis is the problem of automatically constructing a system
that satisfies a temporal specification for every possible behavior of its
environment. Classical synthesis assumes finite-state systems, but many controllers, embedded programs and protocols operate over unbounded data such as integers or reals. For such systems, synthesis amounts to solving infinite-state games, in which the system and the environment alternately update variables over infinite domains. Many techniques and tools have recently been developed for specifications with data, including temporal logics modulo theories, reactive program games, and game structures with program variables~\cite{SamuelDK21,RodriguezS23,MaderbacherB22,AzzopardiSPS25,HeimD25b}.

A central approach to solving infinite-state games is to lift the classical
fixpoint algorithms for finite-state games to a symbolic setting, where sets of
states are represented by first-order formulas~\cite{SamuelDK21,HeimD24}.
The key building block of these algorithms is the computation of
\emph{attractors}: the set of states from which a player can enforce
reaching a given target. Attractors are computed iteratively, by repeatedly
adding the states from which the target can be enforced in one more step.
Over infinite domains, however, this iteration is not guaranteed to
terminate, as the following example illustrates.

\begin{example}\label{ex:motivation-example}
\setlength{\parskip}{0pt}
\begin{figure}[t!]
    \begin{subfigure}[b]{0.52\textwidth}
        \centering
        \input{example-motivation}
        \caption{$\symgame$}\label{fig:game-motivation}
    \end{subfigure}
      \begin{subfigure}[b]{0.47\textwidth}
            \centering    
            
            \[\begin{array}{lll}
       		a^1(l_1) & = & \bot\\
       		a^2(l_1) & = & \mathcolor{blue}{x = 0 \land y = 0} \\
       		a^3(l_1) & = & a^2(l_1)\\
       		a^4(l_1) & = & x = 0 \land y = 0 \vee \mathcolor{blue}{x = 2 \land y = 1} \\
			a^5(l_1) & = & a^4(l_1)\\       		
       		a^6(l_1) & = & x = 0 \land y = 0 \vee x = 2 \land y = 1 \\
       	                &&\phantom{x = 0 \land y = 0 } \vee \mathcolor{blue}{x = 4 \land y = 2} \\
       		 & \ldots & \\
         \end{array}\] 
	\caption{Steps of the attractor computation for $\symgame$.}\label{fig:attr-steps-motivation}
    \end{subfigure}
   
\caption{Symbolic game structure with integer program variables $x$ and $y$, and Boolean input variable $b$. The winning condition requires Player~$\sys$ to eventually reach location $l_3$, starting from the initial location $l_0$ with arbitrary initial values for $x$ and $y$.}\label{fig:examle-motivation}
\end{figure}

Let us consider the synthesis problem shown in \Cref{fig:game-motivation}.
The figure depicts a two-player \emph{symbolic game structure} $\symgame$ that models the interaction between the system player (Player~$\sys$) that represents the reactive system being synthesized, and the environment in which it operates (Player~$\env$).
There are two integer \emph{program variables} $x$ and $y$ that are updated by the system according to the transitions between the \emph{location}s (here $\{l_0,l_1,l_2,l_3\}$) in the game structure. For instance, in location $l_0$ a transition to $l_1$ is only possible if $y \geq 0$, the next value of $y$ (represented by the next-state variable $y'$) must be the same as the current one, and $x$ can be updated freely.
The Boolean variable $b$ is an \emph{input variable}, and its values are selected by the environment.
In location $l_1$ the environment can use $b$ to control whether the system must go to $l_1$ or $l_2$.
In both cases Player~$\sys$ chooses how to update the program variables $x$ and $y$ according to one of the two ways given in the formula $\rho$ (shown in \Cref{fig:game-motivation}).
The synthesis task is to find a strategy for Player~$\sys$ in the game (that is, an implementation of the reactive system we want to synthesize) that enforces the satisfaction of a given property regardless of the sequence of inputs provided by the environment. Here, the property is to eventually reach $l_3$ from $l_0$, for arbitrary initial values of $x$ and $y$.

In this example, such a strategy for Player~$\sys$ indeed exists. To see this, consider first location $l_1$. Regardless of the value of $b$, on each iteration of a loop in $l_1$ (self-loop or via $l_2$), Player~$\sys$ can ensure that $x$ decreases by $2$ and $y$ by $1$. Thus, from any non-negative initial value of $y$ a state where $y=0$ can be reached. Moreover, as this decreases $x$ twice as fast as $y$, Player~$\sys$  can ensure reaching $(x=0,y=0)$, thus enabling the transition to the goal $l_3$, from any state where $x=2 \cdot y$ and $y$ is non-negative. From the initial location $l_0$, when $y \geq 0$, Player~$\sys$ can set $x$ to $2 \cdot y$ and transition to $l_1$, thus ensuring reaching $l_3$ eventually. If, on the other hand, $y < 0$ initially, Player~$\sys$ can transition from $l_0$ to $l_3$ directly. 
Thus, for any initial value of  $x$ and $y$ starting in $l_0$, Player~$\sys$ has a way to reach $l_3$ regardless of how the environment chooses the value of $b$ in each step.

To solve this game, we need to compute the \emph{attractor} for reaching $l_3$. It can be computed backwards, by computing the states from which the goal can be enforced in one step, two steps, and so on, until reaching a fixpoint. \Cref{fig:attr-steps-motivation} shows the initial steps of this computation, focusing on location $l_1$.
If continued, the computation will not terminate, as every second step adds a single new state to the set.
\end{example}

To address the challenge illustrated in the example, techniques such as \emph{attractor acceleration}~\cite{HeimD24} have been proposed. There, ranking arguments called \emph{acceleration lemmas} are used to extend an attractor computation with the effect of a possibly infinite number of steps, helping with reaching a fixpoint.
However, these can fall short in cases like the above example. 
Here, in order to reach a fixpoint in the attractor computation, we need to find the relation between the variables $x$ and $y$, that is $x = 2\cdot y$, and that Player~$\sys$ can enforce decreasing $y$ by exactly $1$ in each loop iteration at location $l_1$. This is challenging for the search for acceleration lemmas, because of the large search space and the cost of checking each acceleration argument.

Our key observation is that the states added in the iterates in \Cref{fig:attr-steps-motivation} (shown in blue) follow a common pattern.
From the three formulas shown in blue, we can infer the \emph{parametric generalization} $x = 2\cdot \paramvar \land y = \paramvar$, which is a formula with an extra integer parameter $\paramvar$ that yields the three blue formulas for $t = 0,1,2$.
Additionally, for any state in $l_1$ where $x = 2\cdot (\paramvar+1) \land y = \paramvar+1$ the system has a strategy to reach $x = 2\cdot \paramvar \land y = \paramvar$ in at most two steps, by either taking the self-loop in $l_1$ or via $l_2$.
For instance, from $x=4 \land y=2$ the system can reach $x=2 \land y=1$.
By repeating this, from any state in the parametric generalization the system can decrease the parameter until it eventually reaches $x=0 \land y=0$.
From this we can construct the \emph{inductive generalization} $x = 2 \cdot y \land y \geq 0$, which represents all states in the \emph{parametric generalization}, by eliminating the parameter $t$.
Adding this infinite set to the attractor in one step leads to a fixpoint here, after propagation to the other locations.

In this paper we propose a framework that (1) infers \emph{parametric generalizations} from steps of the fixpoint computation, (2) validates that progress can be enforced along them, and (3) adds the resulting \emph{inductive generalizations} to the attractor at once. 
In more complex problems, these steps require techniques able to identify suitable generalizations and to establish that progress can be enforced along them.
In many cases, patterns may only emerge in representations of the attractor steps that use predicates combining variables in ways that are not explicitly stated in the game’s definition.
To improve the form of the formulas and make them more amenable to generalization we developed methods to reduce the Boolean structure and discover new predicates.
For example, when applied to the formula $a^6(l_1)$ in \Cref{fig:attr-steps-motivation}, this produces \mbox{$x = 2\cdot y \land y \geq 0 \land y \leq 2$} with the new predicate $x = 2 \cdot y$.
More complex loop structures present another challenge, since, in the presence of nested loops, strategies for decreasing the parameter in a parametric generalization 
may require an unbounded number of steps. To address this, we propose a technique for nesting generalizations. It uses already computed generalizations to show that the parameter of a new parametric generalization can be decreased.

Integrating our method for attractor computation into symbolic game solving algorithms allows us to solve not only reachability, but also Büchi and parity games.

\paragraph{Related Work}
Approaches to infinite-state synthesis include 
symbolic fixpoint computation~\cite{SamuelDK21,SamuelDK23,UnnoTGK23}, 
constraint- and learning-based game solving~\cite{FarzanK18,NeiderT16}, 
abstraction refinement~\cite{MaderbacherB22,AzzopardiSPS25,AzzopardiSP26}, 
and Boolean abstractions of LTL modulo theories~\cite{RodriguezS23,RodriguezS24,RodriguezGS24,RodriguezGS25}.
The closest to our approach is attractor acceleration~\cite{HeimD24,SchmuckHDN24,HeimD25b,HeimD26}.
While acceleration lemmas~\cite{HeimD24} and enforcement summaries~\cite{HeimD26} capture the enforceable effect of loops of the \emph{game structure}, 
we generalize from the \emph{iterates of the fixpoint computation}. 
Moreover, generalization yields ranking arguments whose progress may span several visits to a location, whereas acceleration lemmas~\cite{HeimD24,HeimD26} must make progress on every visit.

The two techniques are hence complementary. Furthermore, we demonstrate that, in certain cases where complex ranking arguments are needed, our approach solves games that are out of reach for existing attractor acceleration.\looseness=-1

In verification, acceleration of transition relations~\cite{BardinFLP08} and widening~\cite{CousotC77} also extrapolate from iterates, but the former is restricted to specific classes of transition systems, and not games, and the latter over-approximates. 
Our generalizations are exact, since every candidate generalization is checked before being applied.
In our setting, the iterates are symbolic attractor layers and
the check concerns a two-player enforcement relation. 

Syntactic anti-unification~\cite{Plotkin70,Reynolds70} of arbitrary structures computes a syntactic generalization that contains holes for the subexpressions where the inputs differ. However, the reliance on syntactic similarity makes these methods fragile when the shape of input expressions changes.
In \cite{MaderbacherB26} anti-unification is combined with syntax-guided synthesis to obtain parametric generalizations of reactive programs. However, the guards in programs are much smaller than the formulas representing the attractor computation iterates during game solving, and they have a more uniform syntax. Thus, this approach is not directly applicable in our case.\looseness=-1

\paragraph{Contributions} Our contributions are as follows.
\begin{itemize}
\item We present a general technique for the computation and utilization of inductive generalization in symbolic attractor computation and strategy synthesis.
Our method for validation of candidate generalizations is based on bounded game solving and nested inductive generalizations. (\Cref{sec:gen-usage})
\item For state-set representations in linear integer arithmetic we provide a method for constructing parametric generalizations of sequences of formulas using a combination of syntactic matching, theory reasoning and geometric operations. (\Cref{sec:gen-compute}) 
\item We implemented our approach in \genissy{}, a prototype built on the open-source tool \issy~\cite{HeimD25b}. On existing benchmarks from the literature, generalization alone performs comparably to attractor acceleration, while their combination solves the most instances. On 38 new benchmarks, generalization outperforms the state of the art, as existing tools solve only 5 of those in total. (\Cref{sec:experiments})
\end{itemize}

%% file: example-motivation.tex
\begin{tikzpicture}[->,>=stealth',shorten >=1pt,auto,node distance=2.5cm, initial text=]
  \tikzstyle{every state}=[fill=none,draw=black,text=black,inner sep=1.5pt, minimum size=12pt,thick]

   \node[state, initial left] (l0) {$\mathit{l_0}$};
   \node[state] (l1) [right of=l0,xshift=.2cm] {$\mathit{l_1}$};
   \node[state] (l2) [right of=l1] {$\mathit{l_2}$}; 
   \node[state, accepting] (l3) [below of=l0, yshift=.65cm] {$\mathit{l_3}$};
  
  \path (l1) edge[loop above]  node {$b \land \rho$} (l1);
  \path (l1) edge[bend left = 10] node[above] {$\neg b \land \rho$} (l2);
  \path (l2) edge[bend left = 10] node[below,yshift=-.1cm] {$x' = x + 2 \land y' = y + 1$} (l1);
  \path (l0) edge node[above] {$y \geq 0 \land y' = y$} (l1);		
  \path (l0) edge node[left] {$y < 0$} (l3);
  \path (l1) edge node[above, sloped] {$x = 0 \land y = 0$} (l3);
  \path (l3) edge[loop left]  node {$\top$} (l3);
  
  \node[rectangle, draw=black] (tau) [below right of=l3, yshift=2.1cm, xshift=1.5cm] {
            $\begin{array}{lll}
            \rho & := & x' = x - 2 \land y' = y - 1\\
            & \lor & x' = x - 4 \land y' = y - 2\\            
            \end{array}$};
\end{tikzpicture}

%% file: symbolic-attr.tex
\paragraph{First-Order Logic and Theories}

Let $\vars$ be the set of all variables, and let $\values$ be the set of all possible values.
For a set $X \subseteq \vars$ of variables, an \emph{assignment} to $X$ is a
function $\assignment: X \to \values$ that maps each variable in $X$ to a value. 
$\assignments{X}$ is the set of all assignments to $X$.
Given two assignments $\assignment_1$ and $\assignment_2$ to disjoint variables,
we denote their combination by $\assignment_1\uplus \assignment_2$.  
For a set of variables $X \subseteq \vars$, 
the set $X'$ consists of the \emph{primed version of the variables in $X$} such that
$X' : = \{x' \mid x \in X\} \subseteq \vars \setminus X$.
For $\assignment \in \assignments{X}$, we define 
the assignment $\assignment' \in \assignments{X'}$ such that 
$\assignment'(x') = \assignment(x)$ for all $x \in X$.
We denote with $\FOLX$ and $\QFX$ the sets of all first-order formulas and quantifier-free formulas, respectively.
For a set of variables $X \subseteq \vars$, 
we denote with $\FOL{X}$ ($\QF{X}$) the formulas (quantifier-free formulas) whose free variables belong to $X$, and
for a formula $\varphi \in \FOLX$, we write $\varphi(X)$ to indicate that the free variables of $\varphi$ are among $X$.
If $X = \{x_1,\ldots,x_n\} \subseteq \vars$, we use $Q X.\alpha$ as a shortcut for $Q x_1.\ldots Q x_n.\alpha$ for $Q \in \{\exists, \forall\}$.
For terms $t_1,\ldots,t_n$, the formula $\varphi[x_1 \mapsto t_1, \dots, x_n \mapsto t_n]$ is obtained from $\varphi$ by the simultaneous replacement of all variables $x_i$ by the terms $t_i$.

We denote by $\assignment \FOLentailsT{\mathcal T} \varphi$ the satisfaction of $\varphi$ by $\assignment$ in the first-order theory $\mathcal T$ for $\varphi \in \FOL{X}$ and $\assignment \in \assignments{X}$. 
We denote by $\semaT{\varphi} := \{\assignment \in \assignments{X} \mid \assignment \FOLentailsT{\mathcal T}  \varphi\}$ the set of assignments that satisfy $\varphi$ in $\mathcal T$. We omit $\mathcal T$ when not relevant.

We restrict our attention to theories that (1) have decidable satisfiability, (2) admit quantifier elimination (we write $\qelim(\varphi)$ for a quantifier-free formula equivalent to $\varphi$), and (3) admit Skolem functions for existential quantifiers. Here, we focus on linear integer arithmetic.
For a quantifier-free formula $\varphi \in \QFX$, we denote with $\atoms(\varphi)$ the set of atomic formulas that appear in $\varphi$. Every such $\varphi$ can be represented in disjunctive normal form (DNF) where $\varphi \equiv \bigvee_{i=1}^{n}\bigwedge_{j=1}^{m_i}\alpha_{i,j}$, where $\alpha_{i,j} \in \atoms(\varphi)$ or $\alpha_{i,j} = \neg \alpha$ for some $\alpha \in \atoms(\varphi)$.
For quantifier-free linear integer arithmetic we use a normal form that is a DNF with atomic formulas of the form $\sum_{j \in [1..|X|]} w_j \cdot x_j \leq k$ with integer variables $x_j$ and integer constants $w_j, k$ (and possibly divisibility constraints).

\paragraph{Two-Player Turn-Based Games}
Two-player turn-based games are commonly adopted as a formal model for the synthesis of reactive systems, as they naturally capture the interaction between the system and the environment in which it operates.
Such games are played over arenas, which represent the states of the game and the moves of the players. Formally, an 
\emph{arena} $G = (V,V_\env,V_\sys,\tau)$ consists of vertices
$V = V_\env \uplus V_\sys$, 
split between the environment ($\env$) and the system ($\sys$) players, 
and a transition relation $\tau \subseteq (V_\env \times V_\sys) \cup (V_\sys \times V_\env)$. 
We assume that the arena is non-blocking, that is, for every $v \in V$, there exists $v' \in V$ such that $(v,v') \in \tau$.
A \emph{play} in $G$ is an infinite sequence of vertices $\pi \in V^\omega$ where 
$(\pi[i],\pi[i+1])\in\tau$ for all $i \in \Nat$.
A \emph{strategy for Player~$p$} is a function
$\sigma: V^*V_{p} \to V$ such that $\sigma(\pi\cdot v) = v'$ implies $(v,v') \in \tau$.  We denote with $\str{p}{G}$ the set of strategies for Player~$p$ in $G$.
A play $\pi$ is consistent with a strategy $\sigma \in \str{p}{G}$ if $\pi[i+1] = \sigma(\pi[0,i])$ for every $i \in \Nat$ where $\pi[i] \in V_p$.
For a vertex $v$, let $\plays_G(v,\sigma)$ be the set of all plays in $G$ that start in $v$ and are consistent with $\sigma$.
A \emph{winning condition} for Player~$\sys$ is a set $\Omega \subseteq V^\omega$ consisting of the infinite sequences of vertices \emph{winning for the system player}. We consider zero-sum games, that is, all sequences in $V^\omega \setminus \Omega$ are \emph{winning for the environment player}.
Thus, a \emph{two-player turn-based game} is a pair $(G,\Omega)$ that consists of an arena $G$ and a winning condition $\Omega$.
A strategy $\sigma \in \str{p}{G}$ is \emph{winning for Player~$p$ from a vertex $v$} if and only if every play in $\plays_G(v,\sigma)$ is winning for Player~$p$.

\paragraph{Symbolic Games}
As a finite representation of two-player games over infinite arenas, we adopt the model of \emph{symbolic game structures} presented in~\cite{HeimD25,HeimD26}.
Symbolic game structures are defined over a set $\inputs$ of \emph{input variables} controlled by the environment, and a set $\progvars$ of \emph{program variables} controlled by the  system in response to the environment inputs.
A \emph{symbolic game structure}~\cite{HeimD26} is a tuple 
$\symgame = (\Loc, \linit,\inputs, \progvars, \dom, \delta)$ with a 
finite set $L$ of (control) \emph{locations}, 
an \emph{initial location} $\linit \in \Loc$,
disjoint finite sets $\inputs, \progvars \subseteq \vars$ of \emph{input and program variables}, respectively,
a \emph{domain} $\dom: \Loc \to \QF{\progvars}$ that restricts the states at each location, and a
\emph{transition relation}
$\delta: \Loc \times \Loc \to \QF{\progvars \cup \inputs \cup \progvars'}$.

A symbolic game structure $\symgame$ represents a two-player turn-based game over a potentially infinite arena
$\sema{\symgame} = (\states, \states_\env,\states_\sys,\tau)$.
The set $\states_\env$ of vertices that belong to the environment consists of pairs $(l,\assmt{x})$ of location $l \in \Loc$ and assignment to the program variables $\assmt{x} \in \assignments{\progvars}$ such that  $\assmt{x}$ satisfies the domain condition $\mathit{dom}(l)$ of the location $l$. Formally, 
$\states_\env := \{ (l,\assmt{x}) \in \Loc \times \assignments{\progvars} \mid \assmt{x} \in\sema{\mathit{dom}(l)}\}$.
These vertices represent the \emph{states} of the game.
At each step of the game, the environment selects values for the inputs $\inputs$, after which the system selects a successor location and values for the program variables $\progvars$ that agree with the transition relation and the function $\dom$. To rule out blocking states, the environment is required to only select so-called \emph{valid inputs}. 
The assignment $\assmt{i} \in \assignments{\inputs}$ to the input variables is a \emph{valid input} in a state $(l,\assmt{x}) \in \states_\env$ iff there exists a state $(l',\assmt{v}) \in \states_\env$ 
such that there is a transition from $(l,\assmt{x})$ to $(l',\assmt{v})$, i.e.,
$\assmt{x} \uplus \assmt{i} \uplus \assmt{v}' \in \sema{\delta(l, l')}$.
The transition relation $\delta$ is required to be \emph{non-blocking}, that is, for every $(l,\assmt{x}) \in \states_\env$ there exists a valid input.
The vertices $\states_\sys$ belonging to the system represent the intermediate situation after the environment has selected a valid input, and are pairs of a state and a respective valid input: 
$\states_\sys :=\{ ((l,\assmt{x}),\assmt{i}) \in \states_\env\times \assignments{\inputs}\mid \validinput(l)(\assmt{x}, \assmt{i}) \}$, where $\validinput(l):= \exists \progvars'.\bigvee_{l' \in L} \validtrans(l,l')$ and 
$\validtrans(l,l') : = \delta(l,l') \land \dom(l')[\progvars \mapsto \progvars']$. The set of all vertices is $\states := \states_\env \cup \states_\sys$.
In a vertex $((l,\assmt{x}),\assmt{i}) \in \states_\sys$, Player~$\sys$ chooses a next state $(l', \assmt{v}) \in \states_\env$ allowed by the transition relation $\delta$, that is, 
$\assmt{x}\uplus \assmt{i} \uplus \assmt{v}' \in \sema{\delta(l,l')}$.
Thus, the transition relation  is defined as 
$\tau := 
\{((l,\assmt{x}),((l,\assmt{x}),\assmt{i})) \mid ((l,\assmt{x}),\assmt{i}) \in \states_\sys\} \cup
\{(((l,\assmt{x}), \assmt{i}),(l',\assmt{v})) \in (\states_\sys \times \states_\env) \mid \assmt{x} \uplus\assmt{i} \uplus \assmt{v}' \in \sema{\delta(l,l')}\}$.
  
In line with~\cite{HeimD25,HeimD26}, we consider symbolic game structures equipped with
\emph{location-based winning conditions}, which are subsets of $\Loc^\omega$ and represent a condition on the infinite sequence of locations visited in a play.
As usual, we consider parity winning conditions defined by a function 
$\kappa: \Loc \to \Nat$ that maps locations to natural numbers called colors and represents the set $K \subseteq \Loc^\omega$ of infinite sequences of locations $l_0l_1 \ldots \in \Loc^\omega$ such that the maximal color occurring infinitely often in the sequence $\kappa(l_0)\kappa(l_1)\ldots$ is odd.
A \emph{symbolic game} $(\symgame,\kappa)$ combines a symbolic game structure $\symgame$ with a location-based parity winning condition $\kappa$. 
The \emph{realizability problem} for symbolic games asks to determine whether there exists a strategy $\sigma$ for Player~$\sys$ that is winning from the initial location $\linit$, that is, for all $(\linit, \assmt{x}) \in \states_\env$ it holds that every play in $\plays_{\sema{\symgame}}((\linit, \assmt{x}),\sigma)$ is winning for Player~$\sys$.
The \emph{synthesis problem} asks to compute such a strategy if one exists.
\looseness=-1

\paragraph{Techniques for Symbolic Attractor Computation}

As discussed in~\cite{HeimD24}, classical algorithms for solving two-player turn-based games over finite graphs can be lifted to symbolic games. One of the building blocks of these algorithms is the computation of the so-called \emph{attractors}.
Given a set of target states $R$ in a symbolic game structure $\symgame$, the \emph{Player-$p$} attractor for $R$ in $\symgame$ consists of the states from which Player~$p$ can enforce that no matter what the other player does the set $R$ will be reached eventually.
More precisely, 
$\attr{\symgame,p}{R} :=
\{s \in \states \mid \exists \sigma \in \str{p}{\sema{\symgame}}.\forall \pi \in \plays_{\sema{\symgame}}(s,\sigma).
\exists i \in \Nat.\;\pi[i]\in R\}.$

For a set of states $R \subseteq \states_\env$, the \emph{enforceable predecessor} of $R$ for Player $p$ in $\sema{\symgame}$ is
\begin{align*}
\cpreX{\sema{\symgame},\sys}(R) &:= \{ s \in \states_\env \mid
   \forall (s, s'') \in \tau.\ \exists (s'', s') \in \tau.\ s' \in R \},\\
\cpreX{\sema{\symgame},\env}(R) &:= \{ s \in \states_\env \mid
   \exists (s, s'') \in \tau.\ \forall (s'', s') \in \tau.\ s' \in R \}.
\end{align*}
The \emph{attractor layers} are defined for ordinals $\beta$ by
$\attrN{\symgame,p}{0}{R} := R$,
$\attrN{\symgame,p}{\beta+1}{R} := \attrN{\symgame,p}{\beta}{R} \cup
   \cpreX{\sema{\symgame},p}(\attrN{\symgame,p}{\beta}{R})$, and
$\attrN{\symgame,p}{\lambda}{R} := \bigcup_{\beta<\lambda} \attrN{\symgame,p}{\beta}{R}$
for limit ordinals $\lambda$. 
Then $\attr{\symgame,p}{R} \cap \states_\env = \bigcup_{\beta} \attrN{\symgame,p}{\beta}{R}$.

In symbolic game structures we can focus on states of the form $(l, \assmt{x}) \in \Loc \times \assignments{\progvars}$ such that $\assmt{x} \in \sema{\dom(l)}$. 
Potentially infinite sets of states are represented using \emph{symbolic states}~\cite{HeimD24}, which are functions from locations to \FOLX\ formulas over $\progvars$.
Formally, the set of symbolic states in $\symgame$ is $\symstates := \Loc \to \FOL{\progvars}$, and the set of states represented by $d \in \symstates$ is 
$\sema{d} := \{(l, \assmt{x}) \in \states \mid \assmt{x} \in \sema{d(l)}\}$.
We lift Boolean operations and $\equiv$ to symbolic states pointwise, write $\lambda l. \bot$ for the empty symbolic state, and $d[l \mapsto \varphi]$ for the symbolic state that maps $l$ to $\varphi$ and agrees with $d$ elsewhere.

The \emph{symbolic enforceable predecessor operator for Player~$p$} maps a symbolic state $d$ to the symbolic state that represents the states from which Player~$p$ can enforce reaching $d$ in one step of the symbolic game (that is, one combined step consisting of a move of $\env$ followed by a move of $\sys$).
Formally, for $d \in \symstates$ and $l \in \Loc$, we have
\[
\begin{array}{llllll}
\cpre{\symgame,\sys}{d}(l) :=&
\dom(l) \land \\
&\forall \inputs. \validinput(l) &\to
&\exists \progvars'. \bigvee_{l' \in L}\validtrans(l,l') &\land  &d(l')[\progvars \mapsto \progvars']\\
\cpre{\symgame,\env}{d}(l) :=&
\dom(l) \land \\
&\exists \inputs. \validinput(l) &\land
&\forall \progvars'. \bigwedge_{l' \in L}\validtrans(l,l') &\to &d(l')[\progvars \mapsto \progvars'].
\end{array}
\]

Using $\cpreX{\symgame,p}$, we define the iterates of the Player-$p$ attractor $\attr{\symgame,p}{\sema{d}}$ for a symbolic state $d$ and $n \in \Nat$ as follows.
\[
\begin{array}{ll}
\sattrN{\symgame,p}{0}{d}  :=& d\\
\sattrN{\symgame,p}{n+1}{d} :=& \sattrN{\symgame,p}{n}{d} \mkern-2mu\vee \mkern-2mu 
\cpreX{\symgame,p}(\sattrN{\symgame,p}{n}{d}). 
\end{array}
\]

By construction, $\sema{\sattrN{\symgame,p}{n}{d}} =
\attrN{\symgame,p}{n}{\sema{d}}$ for all $n \in \mathbb{N}$.

If for some $n \in \Nat$ it holds that $\sattrN{\symgame,p}{n+1}{d} \equiv \sattrN{\symgame,p}{n}{d}$, that is, the sequence of iterates reaches a fixpoint,  then we have that $\sema{\sattrN{\symgame,p}{n}{d}}=\attr{\symgame,p}{\sema{d}}\cap \states_\env$. 
The iterative computation of symbolic attractors might not terminate for games with infinite sets of states. Techniques like \emph{attractor acceleration}~\cite{HeimD24} have the capability to extend the computed attractor in a single computation step with the result of an infinite number of attractor steps.
While these techniques cannot achieve completeness (since the problem is undecidable in general), they are sound: the symbolic sets added by acceleration are indeed subsets of the computed attractor.
The following lemma states a simple fact that provides a generic principle for soundly extending attractor computation.

\begin{lemma}\label{lem:sound-attr-ext}
If $\varphi \in \FOL{\progvars}$, $d,\mathit{target} \in \symstates$ and $l \in \Loc$ are such that \\
$\{(l,\assmt{x}) \in \states \mid \assmt{x} \in \sema{\varphi}\}\subseteq \attr{\symgame,p}{\sema{d}}$ and 
$\sema{d} \subseteq \attr{\symgame,p}{\sema{\mathit{target}}}$, 
\\then it holds that 
$\{(l,\assmt{x}) \in \states \mid \assmt{x} \in \sema{\varphi}\} \subseteq \attr{\symgame,p}{\sema{\mathit{target}}}$. 
\end{lemma}

Given a symbolic game structure $\symgame =(\Loc, \linit,\inputs, \progvars, \dom, \delta)$ and a set of variables $T \subseteq \vars$ such that $T \cap \progvars = \emptyset$ and $T \cap \inputs = \emptyset$, we define the symbolic game structure $\extgame(\symgame, T)$ that extends $\symgame$ with the new program variables $T$, such that each $t \in T$ has domain $t \geq 0$ and is unchanged by the transitions in $\extgame(\symgame, T)$. 
\looseness=-1

%% file: gen-usage.tex
We now present our framework for inductive generalization in fixpoint-based attractor computation.
We give a criterion for soundly extending the attractor with a candidate generalization, whose check reduces to the satisfiability of a quantified formula. We then extend this criterion to consider  previously computed generalizations, called macro steps, which allows generalizations to be nested. We integrate both into an iterative attractor computation procedure. Proofs omitted for space reasons are given in Appendix~\ref{app:proofs-sec-3}.

For the rest of this section, let $\symgame = (\Loc, \linit,\inputs, \progvars, \dom, \delta)$ be a symbolic game structure.
We write $\sattrN{p}{n}{\cdot}$ instead of $\sattrN{\symgame,p}{n}{\cdot}$ when $\symgame$ is clear from the context.

\subsection{Inductive Generalization for Attractor Computation}
\label{sec:gen-definition}
\input{gen-definition}

\subsection{Nesting Generalizations Using Macro Steps}
\label{sec:gen-macro}
\input{gen-macro}

\subsection{Iterative Attractor Computation with Generalization}
\label{sec:attractor-gen}
\input{gen-attractor}

%% file: gen-definition.tex
We begin by introducing the notion of \emph{slice}, which is a sequence of first-order formulas over the program variables whose elements represent subsets of (not necessarily consecutive) layers of the symbolic attractor for a given player. The idea is that the formulas in a slice will serve as instances for the subsequent parametrization and generalization.

\begin{definition}[Slice]\label{def:slice}
For a player $p$, 
a symbolic state $d \in \symstates$, 
location $l \in \Loc$, 
and an integer $N \in \PosNat$, 
the sequence $\varphi_0,\ldots,\varphi_N \in \FOL{\progvars}$ of formulas is a 
\emph{slice} of length $N+1$ 
of the Player-$p$ attractor $\attr{p}{\sema{d}}$ in location $l$ if 
there exists a sequence of ordinals $\beta_0 < \beta_1 < \ldots < \beta_N$ such that 
for every $i \in [0..N]$ it holds that
$\{(l,\assmt{x}) \in \states \mid \assmt{x} \in \sema{\varphi_i}\}
\subseteq \attrN{p}{\beta_i}{\sema{d}}$.
Each formula $\varphi_i$ is called an \emph{element of the slice}.
\end{definition}

One possible slice consists of consecutive layers of the symbolic attractor, that is, the formulas $\sattrN{p}{i}{d}(l)$ for $i \in [0..N]$ form a slice with $\beta_i = i$. 

\begin{example}\label{ex:simple-slice}
\begin{figure}[t!]
    \begin{subfigure}[b]{0.54\textwidth}
        \centering
        \input{example-swap}
        \caption{$\symgame_1$}\label{fig:game-reach}
    \end{subfigure}
      \begin{subfigure}[b]{0.45\textwidth}
            \centering           
       \[\begin{array}{lll}
       		a^1(l_0) & = & \bot\\
       		a^2(l_0) & = & x \leq 0 \land y \leq 0 \\
       		a^3(l_0) & = & x \leq 1 \land y \leq 1 \land x + y \leq 1 \\
       		a^4(l_0) & = & x \leq 2 \land y \leq 2 \land x + y \leq 2 \\
       		 & \ldots & \\
         \end{array}\] 
	\caption{Steps of the attractor computation for $\symgame_1$.}\label{fig:attr-steps}
    \end{subfigure}
    \vspace{-.2cm}
\caption{Symbolic game structure with integer program variables $x$ and $y$, and Boolean input variable $\mathit{swap}$. The winning condition for Player~$\sys$  is to reach $l_1$ starting from $l_0$.}\looseness=-1
\label{fig:examle-simple}
\end{figure}

Consider the symbolic game structure in \Cref{fig:game-reach}, in which Player~$\sys$ is required to reach $l_1$ starting from $l_0$. 
This is  possible for any initial values of $x$ and $y$. 
The reason is that regardless of how Player~$\env$ sets the Boolean input variable $\mathit{swap}$ at each iteration, the value of $x+y$ always decreases by $1$.
To solve this game, we need to compute $\attr{\symgame_1,\sys}{\sema{\mathit{target}}}$ for the symbolic state
$\mathit{target} := (\lambda l.\bot)[l_1 \mapsto \top]$.
\Cref{fig:attr-steps} depicts the first steps of the symbolic attractor computation.
The sequence $\varphi_0 := a^2(l_0),\; \varphi_1 := a^3(l_0),\; \varphi_2 := a^4(l_0)$ is a slice of length $3$ of the Player-$\sys$ attractor $\attr{\symgame_1,\sys}{\sema{\mathit{target}}}$ in location $l_0$.

\end{example}

Next, we define \emph{parametric generalizations} of a sequence of formulas. Their computation for the theory of linear integer arithmetic is the subject of \Cref{sec:gen-compute}. 
In the rest of this section, we show how and under which conditions they yield sound attractor extensions via inductive generalization.
\looseness=-1

\begin{definition}[Parametric Generalization]\label{def:param-gen}
Let $\varphi_0,\ldots,\varphi_N \in \FOL{\progvars}$ be a sequence of formulas over the program variables $\progvars$, and 
$\paramvar \in \vars\setminus (\progvars \cup \inputs)$ be a fresh integer variable, called \emph{parameter}.
We say that a formula $\paramf \in \FOL{\progvars \cup \{\paramvar\}}$ is a 
\emph{parametric generalization} of the sequence $\varphi_0,\ldots,\varphi_N$ if and only if 
$\paramf[\paramvar \mapsto i] \equiv \varphi_i$ for every $i \in [0..N]$. \looseness=-1
\end{definition}

Given a parametric generalization for a sequence of formulas, we obtain an \emph{inductive generalization} by applying quantifier elimination to eliminate the parameter.

\begin{definition}[Inductive Generalization]\label{def:generalized-formula}
Let $\varphi_0,\ldots,\varphi_N \in \FOL{\progvars}$ be a sequence of formulas.
An \emph{inductive generalization} of $\varphi_0,\ldots,\varphi_N$ is a formula 
$\genf := \qelim(\exists \paramvar. \paramvar \geq 0 \land \paramf)$ where 
$\paramf \in \FOL{\progvars \cup \{\paramvar\}}$ is a parametric generalization
 of the sequence $\varphi_0,\ldots,\varphi_N$.
\end{definition}

\begin{excont}{ex:simple-slice}\label{ex:simple-gen}
Consider the slice from before.
It is easy to see that $\theta(x,y,\paramvar):= x \leq \paramvar \land y \leq \paramvar \land x+ y\leq \paramvar$ is a parametric generalization of this slice. 
Note that $\theta$ goes beyond syntactic matching, since $\theta[\paramvar \mapsto 0]$ and $\varphi_0$ are not syntactically equal.\looseness=-1

The inductive generalization of $\theta$ is 
$\genf :=  \qelim(\exists \paramvar. \paramvar \geq 0 \land x \leq \paramvar \land y \leq \paramvar \land x+ y\leq \paramvar)$ and we have that $\genf \equiv \top$.
Here, $\genf$ characterizes precisely the assignments $\assmt{v}$ to $x$ and $y$ such that $(l_0,\assmt{v}) \in \attr{\symgame_1,\sys}{\sema{\mathit{target}}}$. Extending $a^4(l_0)$ with $\genf$ will result in reaching a fixpoint of the symbolic attractor computation in the next step and avoiding divergence. 
\end{excont}

In general, an inductive generalization need not be a sound extension of the attractor, so it must be checked before it is applied and discarded otherwise.\looseness=-1 

\subsubsection{Bounded Verification of Candidate Generalizations}
Let $\paramf \in \FOL{\progvars \cup \{\paramvar\}}$ be a parametric generalization of a slice of the Player-$p$  attractor $\attr{p}{\sema{d}}$ in location $l$. 
To show, using \Cref{lem:sound-attr-ext}, that the states described by
$\genf = \qelim(\exists \paramvar. \paramvar \geq 0 \land \paramf)$
can soundly be added to the attractor, we require that Player~$p$ can enforce progress towards $d$ along the instances of $\paramf$: for every $i \in \Nat$, from every state in $l$ satisfying $\paramf[\paramvar \mapsto (i+1)]$, Player~$p$ can enforce reaching, within a fixed number $m$ of steps, a state in $l$ satisfying
 $\bigvee_{j \leq i}\paramf[\paramvar \mapsto j]$ or a state in $d$.
This criterion is formalized in the next lemma.\looseness=-1

\begin{restatable}{lemma}{lemmasoundgen}
\label{lem:sound-gen}
Let $d \in \symstates$, $l \in L$, and let 
$\paramf \in \FOL{\progvars \cup \{\paramvar\}}$ be such that
$\sema{\paramf[t \mapsto 0]} \subseteq 
\sema{d(l)}$.
\textbf{If there is an $m \in \Nat$ such that for every $i \in \Nat$} it holds that
\[\sema{\paramf[\paramvar \mapsto (i+1)]} \subseteq 
\sema{\sattrN{p}{m}{d[l \mapsto \bigvee_{j \leq i}\paramf[\paramvar \mapsto j] \vee d(l)]}(l)},\label{eq:condition}\tag{$\star$}\] 
\textbf{then}
$\{(l,\assmt{x}) \in \states \mid \assmt{x} \in \sema{\paramf[\paramvar \mapsto i]}\}\subseteq \attr{p}{\sema{d}}$ for all $i \in \Nat$, and hence,
$\{(l,\assmt{x}) \in \states \mid \assmt{x} \in \sema{\genf}\}\subseteq \attr{p}{\sema{d}}$ for the inductive generalization $\genf := \qelim(\exists \paramvar. \paramvar \geq 0 \land \paramf)$.
\end{restatable}
In particular, the precondition holds if $\paramf$ is a parametric generalization of a slice $\varphi_0,\dots,\varphi_N$ of 
$\attr{p}{\sema{d}}$ in location $l$ with $\sema{\varphi_0} \subseteq \sema{d(l)}$, since $\paramf[\paramvar \mapsto 0] \equiv \varphi_0$.

Since $m$ is fixed, checking  (\ref{eq:condition}) for all $i$ reduces to a satisfiability check of a  \FOLX\ formula built from $\theta$ and $m$ (\Cref{sec:attractor-gen}). However, (\ref{eq:condition}) may fail for some $i$ even though
$\{(l,\assmt{x}) \in \states \mid \assmt{x} \in \sema{\genf}\} \subseteq \attr{p}{\sema{d}}$.
Our implementation therefore increases $m$ gradually
(\Cref{sec:experiments}), balancing the trade-off between efficiency and generality.
The game in \Cref{ex:motivation-example} is one in which a value of $m$ greater than $1$ is needed to succeed.

\begin{excont}{ex:motivation-example}\label{ex:worked-ex1}
We return to our motivating example. Taking the slice 
$\varphi_0 := x=0 \land y=0$, $\varphi_1 := x=2 \land y=1$, and $\varphi_2 := x=4 \land y=2$, at location $l_1$, we obtain 
the parametric generalization
$\paramf := x=2\cdot \paramvar \land y= \paramvar$.
The formula $\paramf$ satisfies condition (\ref{eq:condition}) for $m=2$ and $d  = a^2$.
The inductive generalization $\genf := \qelim(\exists \paramvar.  \paramvar \geq 0 \land x = 2 \cdot \paramvar \land y = \paramvar) \equiv y \geq 0 \land x = 2 \cdot y$  is thus in the  attractor set, and leads to its convergence.
\end{excont}

%% file: example-swap.tex
\begin{tikzpicture}[->,>=stealth',shorten >=1pt,auto,node distance=2.5cm, initial text=]
  \tikzstyle{every state}=[fill=none,draw=black,text=black,inner sep=1.5pt, minimum size=12pt,thick]

   \node[state, initial left] (l)     {$\mathit{l_0}$};
   \node[state, accepting] (d) [right of=l,xshift=.6cm] {$\mathit{l_1}$};

  \path (l) edge[loop above]  node {
  	$\begin{array}{ll}
          & \phantom{\neg}\mathit{swap}\; \land x' = y - 1 \land y' = x\\
     \lor & \phantom{\neg}\mathit{swap}\; \land x' = y \land y' = x - 1\\
     \lor & \neg\mathit{swap}\; \land x' = x - 1 \land y' = y\\
     \lor & \neg\mathit{swap}\; \land x' = x \land y' = y - 1\\
  	\end{array}$} (l);
  \path (l) edge  node[below] {$x \leq 0 \land y \leq 0$} (d);
  \path (d) edge[loop above]  node {$\top$} (d);
\end{tikzpicture}

%% file: gen-macro.tex
One way to weaken the restriction of condition (\ref{eq:condition}), which allows only a fixed number $m$ of $\cpreX{}$ steps, is to allow using the result of previously computed generalizations as  \emph{macro steps} in the bounded attractor iteration.
The following example motivates this idea.
\looseness=-1

\begin{example}\label{ex:l2-gen}
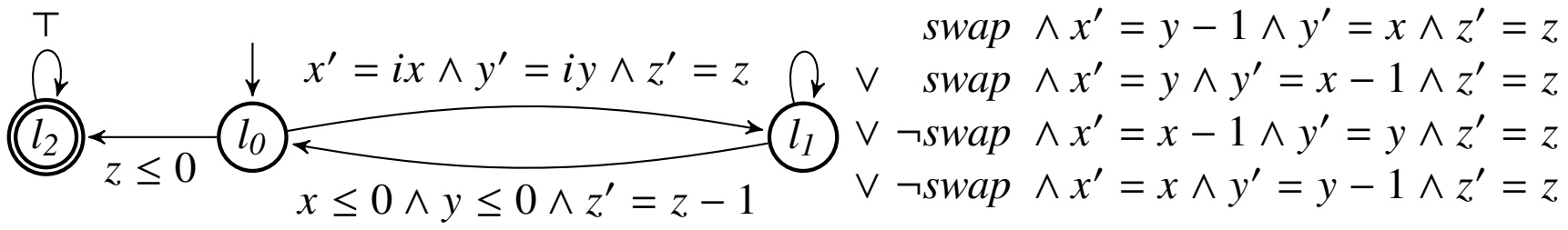
\begin{figure}[t!]
        \centering
        \input{example-l2}
        \vspace{-.2cm}
\caption{Symbolic game structure $\symgame_2$ with integer program variables $x$, $y$, and $z$, integer input variables $ix$, $iy$, and Boolean input variable $\mathit{swap}$ . The winning condition requires Player~$\sys$ to eventually reach location $l_2$, starting from the initial location $l_0$.}
\label{fig:game-l2-gen}
\end{figure}

Consider the symbolic game structure $\symgame_2$ in \Cref{fig:game-l2-gen}.
Location $l_1$ mirrors location $l_0$ from $\symgame_1$ in \Cref{fig:examle-simple}, but with an added variable $z$ that is only updated when exiting $l_1$. 
Thus, when solving the game, we need to apply generalization in $l_1$ as in \Cref{ex:simple-slice} for different sets of values of $z$, that is, for $z\leq 1$, $z \leq 2$, ....
More precisely, we will have the following sequence of symbolic states in $l_0$ and generalizations in $l_1$.
\[\begin{array}{lllllll}
    a^1(l_0) & = & \bot     &\\
    a^2(l_0) & = & z \leq 0 &\\
    a^3(l_0) & = & z \leq 1 & \phantom{\ldots} & \paramf_0 & = & x \leq t \land y \leq t  \land x+ y\leq t \land z \leq 1\\
    a^4(l_0) & = & z \leq 2 & \phantom{\ldots} & \paramf_1 & = & x \leq t \land y \leq t  \land x+ y\leq t\land z \leq 2\\
    a^5(l_0) & = & z \leq 3 & \phantom{\ldots} & \paramf_2 & = & x \leq t \land y \leq t \land x+ y\leq t \land z \leq 3
 \end{array}\] 
 For location $l_0$, we obtain the parametric generalization $z \leq t$, but there is no finite bound $m$ for which condition (\ref{eq:condition}) can be established, since decreasing $z$ requires an unbounded number of steps in $l_1$.
 To show this, we need to establish that for any value of $z$ we can exit location $l_1$, by decreasing $x$ and $y$.
 We can do this by generalizing the generalizations in $l_1$ which results in $x \leq t \land y \leq t \land x+ y\leq t \land z \leq t_1 +1$, where the new parameter $t_1$ replaces the concrete bounds on $z$.
We refer to this as a \emph{macro step}, as it can be used to summarize an unbounded number of steps in $l_1$ in a ``single step''. This macro step can be used to show the validity of the parametric generalization in $l_0$: whenever $z \leq t+1$ we can enforce $z \leq t$ by going to $l_1$, reducing $x$ and $y$ to at most $0$, and returning to $l_0$.

\end{example}

Based on the above observation, we define \emph{macro steps} for Player $p$ at a given location $l_{\macro}$, which are parameterized formulas $\paramf$ whose parameter set $T$ includes a designated parameter $t$ such that for every $i \in \Nat$, from any state in location $l_{\macro}$ satisfying the $(i+1)$-th instance formula  $\paramf[\paramvar \mapsto (i+1)]$, Player $p$ can enforce reaching the set of states in location $l_{\macro}$ represented by the disjunction $\bigvee_{j \leq i}\paramf[\paramvar \mapsto j]$ in the symbolic game structure $\extgame(\symgame, T)$. This is formalized in the next definition.
 
\begin{definition}[Macro Step]\label{def:macro-step}
A macro step for Player $p$ is a tuple 
$\macro = (l_{\macro}, \paramvars, \paramvar, \paramf)$ 
where $l_{\macro} \in \Loc$ is a location in $\symgame$, 
$\paramvars \subset \vars \setminus (\progvars \cup \inputs)$ is a finite set of \emph{parameter variables}, 
$\paramvar \in \paramvars$ is a \emph{parameter},
and $\paramf \in \FOL{\progvars \cup \paramvars}$ is a formula over $\progvars$ and the parameters in $T$ such that \looseness=-1
\begin{multline}\label{eq:condition-macro}\tag{$\star\star$}
\{
(l_{\macro},\assmt{x}) \in \states_{\extgame(\symgame, T)} \mid \assmt{x} \in
\sema{\Delta(T) \land \paramf[\paramvar\mapsto(t+1)]}\} \\
\subseteq
\attr{\extgame(\symgame, T),p}
{\sema{(\lambda l.\bot)[l_{\macro} \mapsto \lowerf(\theta)]}},
\end{multline}
where 
$\Delta(T) := \bigwedge_{\paramvar'' \in T}\paramvar'' \geq 0$, 
$\lowerf(\theta) := 
\exists \paramvar'. \paramvar' \geq 0 \land \paramvar' \leq \paramvar \land \paramf[\paramvar \mapsto \paramvar']$ and 
$\paramvar' \not\in \progvars \cup T$.
\end{definition}

We apply macro steps when verifying further candidate generalizations, i.e., in the bounded symbolic attractor computation in a game structure $\extgame(\symgame,\paramvars')$ extended with parameters $\paramvars'$ (at least the parameter of the generalization being verified).
To this end, we instantiate the parameters of the macro step other than $t$ by a \emph{parameter mapping function}  $f : T\setminus\{t\} \to T'$. In \Cref{ex:l2-gen}, parameter $t_1$ of the macro step is mapped to the parameter $t$ of the generalization in $l_0$.
The next lemma establishes that macro steps can then be soundly used in symbolic attractor computation.

\begin{restatable}[Macro Step Application]{lemma}{lemmamacroapplication}
\label{lem:macro-application}
Let $\macro = (l_{\macro}, \paramvars, \paramvar, \paramf)$ be a macro step and let $d$ be a symbolic state in the symbolic game structure $\extgame(\symgame, \paramvars')$ for some finite set of parameters $\paramvars'$. 
If there exists a parameter mapping function 
$f:  T \setminus \{t\} \to \paramvars'$ 
such that 
$\sema{\Delta(T') \land f(\paramf[\paramvar \mapsto 0])} \subseteq \sema{d(l_\macro)}$, where $\Delta$ is defined in~\Cref{def:macro-step}, 
then it holds that
\[
\{(l_{\macro},\assmt{x}) \in \states_{\symgame'} \mid \assmt{x} \in
\sema{\Delta(T') \land f(\qelim(\exists \paramvar. \paramvar \geq 0 \land \paramf))}\} \subseteq 
\attr{\symgame',p}{\sema{d}},\]
where $\symgame' = \extgame(\symgame, \paramvars')$ and $f(\varphi)$ denotes the formula obtained from $\varphi \in \FOL{\progvars \cup \paramvars \setminus \{t\}}$ by the application of the parameter substitution represented by the function $f$.
\end{restatable}

\Cref{lem:macro-application} allows us to use the formula $\theta$ of a macro step to extend symbolic attractor computation. As we would like to nest the application of macro steps, that is, use already computed macro steps to derive new macro steps, we must ensure that we do not introduce unsound cyclic dependencies, such as establishing condition (\ref{eq:condition-macro}) for $\macro$ using $\macro$ itself. To this end, we introduce a hierarchy of macro steps. Intuitively, a macro step is at level $\macroNestingIdx$, if its condition can be established using a bounded number of $\cpreX{p}$ steps and macro steps of levels less than $\macroNestingIdx$. The macro steps at level $0$ are those that can be established using only $\cpreX{p}$ steps.
Formally, we define \emph{level-$n$ pseudo macro steps}, and then show that every level-$n$ pseudo macro step is a macro step according to \Cref{def:macro-step}. 
A \emph{pseudo macro step} is a tuple 
$\macro = (l_{\macro}, \paramvars, \paramvar, \paramf)$ 
where $l_{\macro} \in \Loc$ is a location in $\symgame$, 
$\paramvars \subset \vars \setminus (\progvars \cup \inputs)$ is a finite set of parameters, 
$\paramvar \in \paramvars$ is a parameter,
and $\paramf \in \FOL{\progvars \cup \paramvars}$.\looseness=-1

Before we define the hierarchy, we extend the notion of bounded symbolic attractor with a parameter representing a set $M$ of pseudo macro steps. At every step, we can apply pseudo macro steps equipped with a suitable parameter mapping function.

Consider a symbolic state $d$ in some  $\symgame' = \extgame(\symgame, \paramvars')$,
and a finite set $M$ of pseudo macro steps.
We let
$\sattrN{\symgame',p}{0}{d,M}  := d$. For $m \in \Nat$,
if $d^m := \sattrN{\symgame',p}{m}{d,M}$, we define
$\sattrN{\symgame',p}{m+1}{d,M} := d^m \vee \cpreX{\symgame',p}(d^m) \vee \mpreX{\symgame',p}(d^m,M), \text{ where}$
\[\mpreX{\symgame',p}(d',M) := \mkern-22mu
\bigvee_{
\substack{(l_{\macro}, \paramvars, \paramvar, \paramf) \in M,\\ f: \paramvars \setminus \{\paramvar\} \to \paramvars'\\
 \sema{\Delta(T') \land  f(\paramf[\paramvar \mapsto 0])} \subseteq \sema{d'(l_\macro)}}}\mkern-22mu
(\lambda l.\bot)[l_\macro \mapsto \Delta(T') \land 
f(\qelim(\exists \paramvar. \paramvar \geq 0 \land \paramf))].\]

A \emph{level-$0$} pseudo macro step is a
pseudo macro step $\macro = (l_{\macro}, \paramvars, \paramvar, \paramf)$ 
where there exists $m \in \Nat$ with
$\sema{\Delta(T) \land\paramf[ \paramvar \mapsto (t+1)]} \subseteq 
\sema{\sattrN{\extgame(\symgame, T),p}{m}
{(\lambda l.\bot)[l_{\macro} \mapsto \lowerf(\theta)],\emptyset}(l_{\macro})}$. 
For $n \in \Nat$, a \emph{level-$(\macroNestingIdx+1)$} pseudo macro step is a
pseudo macro step $\macro = (l_{\macro}, \paramvars, \paramvar, \paramf)$ 
for which there exist $m \in \Nat$ and a finite set $M$ of pseudo macro steps of levels at most $\macroNestingIdx$ such that
$\sema{\Delta(T) \land\paramf[\paramvar \mapsto (t+1)]} \subseteq 
\sema{\sattrN{\extgame(\symgame, T),p}{m}
{(\lambda l.\bot)[l_{\macro} \mapsto \lowerf(\theta)],M}(l_{\macro})}$.
In this case, we say that $\macro$ is a \emph{pseudo macro step with $M$.}

\begin{restatable}[Macro Step Nesting]{lemma}{lemmamacronesting}
\label{lem:macro-nesting}
For every $\macroNestingIdx \in \Nat$, if $\macro = (l_{\macro}, \paramvars, \paramvar, \paramf)$ is a level-$\macroNestingIdx$ pseudo macro step, then $\macro$ is a macro step according to \Cref{def:macro-step}.
\end{restatable}

The criterion  of \Cref{lem:sound-gen} can be established with the help of macro steps, and checked for all $i$ at once by keeping $t$ symbolic in the game structure $\extgame(\symgame,\{\paramvar\})$.

\begin{restatable}{lemma}{lemmasoundgenmacros}\label{lem:sound-gen-macros}
Let $d \in \symstates$, $l \in L$, $m \in \Nat$,
let $\macros$ be a finite set of macro steps, and let 
$\paramf \in \FOL{\progvars \cup \{\paramvar\}}$ be such that
$\sema{\paramf[t \mapsto 0]} \subseteq 
\sema{d(l)}$. 
If
\[
  \sema{\paramvar \geq 0 \wedge 
  \theta[\paramvar \mapsto (\paramvar + 1)]} \subseteq
  \sema{\sattrN{\extgame(\symgame,\{\paramvar\}),p}{m}{
       d[l \mapsto \Lambda(\paramf) \vee d(l)], \macros}(l) }\label{eq:condition-macros}\tag{$\star^{M}$}
\]
then $\{(l,\assmt{x}) \in \states \mid \assmt{x} \in \sema{\genf}\} \subseteq  \attr{p}{\sema{d}}$ for $\genf := \qelim(\exists \paramvar. \paramvar \geq 0 \land \paramf)$.
\end{restatable}

%% file: example-l2.tex
\begin{tikzpicture}[->,>=stealth',shorten >=1pt,auto,node distance=2.5cm, initial text=]
  \tikzstyle{every state}=[fill=none,draw=black,text=black,inner sep=1.5pt, minimum size=12pt,thick]

   \node[state, initial above] (l0)     {$\mathit{l_0}$};
   \node[state] (l1) [right of=l0,xshift=1.5cm]     {$\mathit{l_1}$};
   \node[state, accepting] (d) [left of=l0, xshift=1cm] {$\mathit{l_2}$};

  \path (l0) edge[bend left = 10]  node {$x' = ix \land y' = iy \land z' = z$} (l1);
  \path (l0) edge  node {$z \leq 0$} (d);
  \path (l1) edge[bend left = 10]  node {$x \leq 0 \land y \leq 0 \land z' = z - 1$} (l0);
  \path (l1) edge[loop above]  node[right,xshift=.2cm,yshift =-.4cm] {
  $\begin{array}{ll}\footnotesize
        & \phantom{\neg}\mathit{swap}\; \land x' = y - 1 \land y' = x \land z' = z\\
   \lor & \phantom{\neg}\mathit{swap}\; \land x' = y \land y' = x - 1 \land z' = z\\
   \lor & \neg\mathit{swap}\; \land x' = x - 1 \land y' = y \land z' = z\\
   \lor & \neg\mathit{swap}\; \land x' = x \land y' = y - 1 \land z' = z\\
  \end{array}$} (l1);
  \path (d) edge[loop above]  node {$\top$} (d);
\end{tikzpicture}

%% file: gen-attractor.tex
\SetAlgoSkip{0}
\SetKwComment{Comment}{/* }{ */}

\begin{algorithm}[tb]
\SetAlgoVlined
\SetKwProg{Fn}{function}{}{}
\DontPrintSemicolon
\SetKwFunction{pick}{pick}  

\Fn{\upsc{AttractorGeneralization}($\symgame$,
     $p \in \{\sys,\env\}$,
     $\mathit{target} \in \symstates$)}{        
      $a^0$ := $\lambda l.~\bot$;
         $a^1$ := $\mathit{target}$;
         \pick suitable $B \in \Nat$ with $B \geq 2$;
         $\macros$ := $\emptyset$\;
      \For{$n=1,2,\ldots$}{
         \lIf{$a^{n} \equiv a^{n-1}$}{\Return $a^n$}
        $\upsc{ComputeMacroSteps}(\symgame, p, \macros)$\;
         $a^n(l_g)$ := $a^n(l_g) \lor 
        \upsc{Generalize}(\symgame, p, a^{n-B},\ldots,a^n, l_g, \macros)$ for some $l_g \in L$\;
         $a^{n+1} := a^n \lor \cpre{\mathcal G,p}{a^n}$\;
}
}

\Fn{\upsc{Generalize}($\symgame$,
     $p \in \{\sys,\env\}$,
     $a^{n-B},\ldots,a^n \in \symstates$, 
     $l_g \in \Loc$,
     $\macros$)}{
     
     \pick $k_{max} \in \PosNat$; \pick $m \geq k_{max}$\;      
     \For{slice $(\varphi_0,\ldots,\varphi_N) \in\slices(a^{n-B}(l_g),\ldots,a^n(l_g),k_{max})$}{
        $\paramf$ := $\paramgen(\varphi_0,\ldots,\varphi_N)$\;
        \If{$\paramf \neq \bot$}{
            \If{$\upsc{UNSAT}(\upsc{\computegencex}(\symgame,p,a^{n-B},\ldots,a^n,\paramf,m,l_g,\macros))$}{
                 $\macros$ := $\macros \cup \{(l_g, \{t\}, t, \paramf)\}$ if \upsc{PseudoMacroStep}$((l_g, \{t\}, t, \paramf),\macros)$\;
                \KwRet{$\qelim(\exists \paramvar. \paramvar \geq 0 \land \paramf)$}
            }\Else{
                \KwRet{$\upsc{\boundedgen}(\symgame,p,a^{n-B},\ldots,a^n,\paramf,m,l_g,M)$}      
            }
        }
     }
    \KwRet{$\bot$}
}

\Fn{\upsc{ComputeMacroSteps}($\symgame$,
     $p \in \{\sys,\env\}$, $\macros$)}{
        \For{$((l,\paramvars,\paramvar,\paramf_0),\dots,(l,\paramvars,\paramvar,\paramf_N)) \in \macros^{*}$ with $\theta_0,\ldots,\theta_N$ pairwise distinct}{
            $\paramf$ := $\paramgen(\paramf_0,\ldots,\paramf_N)$ \Comment{introduces parameter $t'$}
            \If{$\paramf \neq \bot$ and \upsc{PseudoMacroStep}$((l, T\cup\{t'\}, t, \paramf),\macros)$}{
                $M$ := $M \cup \{(l, T\cup\{t'\}, t, \paramf)\}$
            }
        }
        
    }

\caption{Attractor Computation with Inductive Generalization.}
\label{alg:attractor-with-gen}
\end{algorithm}

We are now ready to present \textsc{AttractorGeneralization}, our symbolic attractor computation procedure augmented with inductive generalization and macro steps, shown in Algorithm \ref{alg:attractor-with-gen}.
Constructing a program from it is described in Appendix \ref{app:gen-synthesis}.
\textsc{AttractorGeneralization} follows the classical symbolic fixpoint computation, but it maintains a set $\macros$ of discovered macro steps, and at any step it can invoke the procedure \textsc{Generalize}, which takes 
a location $l_g$ and 
a suffix $a^{n-B},\ldots,a^n$ of the sequence of attractor subsets computed so far,
with the property that 
for all $i \in [0..B-1]$ it holds that  $a^{n-i}(l_g) \equiv a^{n-i-1}(l_g) \vee \cpre{\symgame,p}{a^{n-i-1}}(l_g)$. That is, for location $l_g$, these correspond to $B$ concrete $\cpreX{\symgame,p}$ application steps. 
\textsc{Generalize} tries to compute a parametric generalization $\paramf$ for this sequence of formulas, for which it checks the soundness criterion in \Cref{lem:sound-gen-macros} at location $l_g$ using the macro steps from $\macros$. If successful, it returns the inductive generalization $\qelim(\exists \paramvar. \paramvar \geq 0 \land \paramf)$.
Otherwise, it returns a bounded generalization $\bigvee_{i \leq i_{bound}} \paramf[\paramvar \mapsto i]$ such that condition (\ref{eq:condition-macros}) holds for all values $\paramvar < i_{bound}$ of the parameter. If unsuccessful, \textsc{Generalize} returns $\bot$.

More concretely, we assume a procedure $\slices$, which given 
a sequence of formulas $\psi_0,\dots,\psi_K$ and $k_{max} \in \PosNat$,
yields a finite set of slices that are sequences $\varphi_0,\ldots,\varphi_N$ such that for some $j_0 \in \Nat$ and $0 < k \leq k_{max}$ and every $i \in [0..N]$, $\varphi_i$ is (a disjunct of) $\psi_{j_0+i \cdot k}$.
We call such a sequence a $k$-slice of $\psi_0,\dots,\psi_K$.
Applied to the iterates $a^{n - B}(l_g),\ldots,a^n(l_g)$, which are contained in $\attr{p}{\sema{\mathit{target}}}$, these are slices of $\attr{p}{\sema{\mathit{target}}}$ in location $l_g$ in the sense of~\Cref{def:slice}.
For a chosen value of the parameter $k_{max}$, \textsc{Generalize} iterates over the slices in $\slices(a^{n-B}(l_g),\ldots,a^n(l_g),k_{max})$ and tries to compute an inductive (or bounded) generalization. 
To this end, it invokes $\paramgen$ which returns a parametric generalization of the slice as per \Cref{def:param-gen} or $\bot$ if it cannot find one. 
$\paramgen$ is applied analogously to formulas over $\progvars \cup \paramvars$, introducing a fresh parameter $t' \not\in \progvars \cup \paramvars \cup \inputs$.
We discuss one possible realization of \paramgen\ in \Cref{sec:gen-compute}.
If a parametric generalization $\paramf$ is found, \textsc{Generalize} then checks the soundness condition (\ref{eq:condition-macros}). 
This is done by first invoking the function \computegencex, which constructs the formula $\gencex \in \FOL{\progvars \cup \{\paramvar\}}$ defined as follows, where $\lowerf(\theta)$ is as in \Cref{def:macro-step}:
\[
\begin{array}{rl}
\gencex := & 
\paramvar \geq 0 \land 
\paramf[\paramvar \mapsto (\paramvar+1)] \land \\
&\neg\sattrN{\extgame(\symgame, \{t\}),p}{m}{a^{n}[l_g \mapsto \lowerf(\theta) \vee a^{n}(l_g)], \macros}(l_g).
\end{array}
\]

To construct the formula \gencex, \computegencex\ performs symbolic attractor computation for $m$ steps in the symbolic game structure augmented with the parameter $\paramvar$, using the macro steps in $\macros$.
Intuitively, \gencex\  
 represents the assignments 
$\assignment \in \assignments{\progvars \cup \{\paramvar\}}$ such that
$\assignment(\progvars) \in 
\sema{\paramf[\paramvar \mapsto (\assignment(\paramvar)+1)]}$, $\assignment(\paramvar) \geq 0$ 
and such that from $(l_g,\assignment(\progvars))$ Player $p$ \emph{cannot enforce} reaching the 
symbolic state 
$a^n[l_g \mapsto \bigvee_{j \leq \assignment(\paramvar)}\paramf[\paramvar \mapsto j] \vee a^n(l_g)]$
in at most $m$ iterations of $\cpreX{\extgame(\symgame, \{t\}),p}$ and macro steps from $M$.
Thus, by construction, the formula $\gencex$ is unsatisfiable if and only if condition (\ref{eq:condition-macros}) in \Cref{lem:sound-gen-macros} holds for  $d = a^n$ and $l = l_g$.
If \gencex\ is unsatisfiable, \textsc{Generalize} returns an inductive generalization. Additionally, if $(l_g,\{t\},t,\theta)$ is a pseudo macro step with $M$, it is added to $M$.
If \gencex\ is satisfiable, the result is a bounded generalization computed via \boundedgen.
In order to compute a bounded generalization, \boundedgen\ needs to find $i_{bound} \in \Nat$ such that the soundness criterion is satisfied for all $i < i_{bound}$. The value $i_{cex}$ of the parameter variable $\paramvar$ in the model of  $\gencex$ provides an upper bound on $i_{bound}$, and hence \boundedgen\ only needs to consider a finite number of values. 
If fewer than $B$ plain $\mathit{CPre}$ steps have been performed at $l_g$ since initialization or the last successful generalization, \textsc{Generalize} returns $\bot$ immediately.

\textsc{AttractorGeneralization} invokes \textsc{ComputeMacroSteps}  to compute new macro steps via parametric generalization of existing ones.
It tests sequences of macro steps that share location and parameters, but have pairwise different formulas.
If the resulting generalization is a pseudo macro step with $\macros$, it is added to $\macros$ and can subsequently be used in \textsc{Generalize} and \textsc{ComputeMacroSteps}.
Macro steps computed in this way have the same parameter $t$ as the macro steps from which they were computed, but the additional parameter allows applying them in more situations.
Both \textsc{Generalize} and \textsc{ComputeMacroSteps} invoke \textsc{PseudoMacroStep} to check whether a given tuple $(l,\paramvars,\paramvar,\theta)$ is a pseudo macro step with $\macros$.
It checks the condition in the definition of pseudo macro steps using a formula analogous to $\mathsf{GenCex}$. Note that if this check succeeds, then the level of the new macro step is at most $|M| + 1$.

%% file: gen-computation.tex
In this section we describe a realization of the procedure \textsc{ParamGen} for linear integer arithmetic. 
We begin by describing the procedure for slices whose formulas are conjunctions of inequalities and its lifting to formulas in DNF.
Since  the syntactic form of the attractor layers strongly affects whether a generalization is found, \Cref{sub:simplification} presents a simplification procedure, based on redundancy elimination and on merging polyhedra via their convex hull, that brings the layers into a form more amenable to generalization.\looseness=-1

\subsection{Generalization of Conjunctions of Atomic Formulas}\label{sec:gen-conj}
Following \Cref{def:param-gen}, a parametric generalization of a sequence  $\varphi_0, \varphi_1, \ldots, \varphi_N$ is a formula $\paramf$ such that $\paramf[\paramvar \mapsto n] \equiv \varphi_n$ for all $n \in [0..N]$.
This section describes an algorithm to compute such generalizations for formulas $\varphi_n$ of the shape $\bigwedge_{r \in [0..R]} \sum_{j \in [1..|\progvars|]} w_{r,j} \cdot x_j \leq k_r$, a conjunction of inequalities.
That is, we assume that equalities are represented by two inequalities. Additionally, we assume that no inequality is redundant, that is, no inequality is implied by the other conjuncts in $\varphi_n$. 

Algorithm \ref{alg:gen-poly} computes a parametric generalization of such sequences of formulas, or returns $\bot$ if it fails to do so.
The main idea is to incrementally replace inequalities that appear in a similar shape in multiple formulas, by a common parametric form. 
More concretely, if a set of inequalities can be generalized using a linear function of $\paramvar$, the parametric inequality is added to the generalization and the corresponding inequalities are removed from their respective formulas. This process is repeated until either no inequalities remain, in which case the computed generalization is returned, or some inequalities could not be removed, in which case the method fails.

In the listing of Algorithm \ref{alg:gen-poly}, we use quasiquotations to distinguish syntactic operations, that is, a term in $\syn{\cdot}$ is a syntactic object. 
Meta variables that are themselves syntactic terms can be included using the splice notation $\splice{\cdot}$. 
For example, if $a = \syn{x+1}$ then $\syn{\splice{a} > n} = \syn{x+1>n}$. 
The algorithm iterates over all pairs of inequalities from different formulas with a shared left-hand side.
For each pair it computes a linear function that generalizes the right-hand sides.
This gives a generalized inequality that is added to the generalization if it can be soundly added to all formulas.
Finally, all inequalities that are made redundant by the new one are removed from their respective formulas. \looseness=-1

\begin{example}\label{ex:gen-simple}
Let us consider the formulas obtained as attractor steps in \Cref{fig:examle-simple}.
 \[\begin{array}{lllllll}
		\varphi_0 & = & x \leq 0 & \land & y \leq 0 \\
		\varphi_1 & = & x \leq 1 & \land & y \leq 1 & \land & x + y \leq 1 \\
		\varphi_2 & = & x \leq 2 & \land & y \leq 2 & \land & x + y \leq 2 \\
		\paramf   & = & x \leq t & \land & y \leq t & \land & x + y \leq t \\
 \end{array}\]

The parametric generalization is computed as follows.
First, from the pair $x \leq 0$ in $\varphi_0$ and $x \leq 1$ in $\varphi_1$ the inequality $x \leq t$ is computed.
It is added to $\paramf$ and the inequalities $x \leq 0$, $x \leq 1$, and $x \leq 2$ are removed from their respective formulas.
In this case, a matching inequality is removed from every formula.
Next, $y \leq t$ is handled analogously.
Finally, from $x + y \leq 1$ and $ x + y \leq 2$ the algorithm computes $x + y \leq t$. 
It has no corresponding element in $\varphi_0$, but it can still be added to the generalization because it is implied by $\varphi_0$.
Now all inequalities in the input formulas have been generalized and the algorithm returns $\paramf = x \leq t \land y \leq t \land x + y \leq t$.
\end{example}

\begin{algorithm}[t!]
\SetAlgoVlined
\SetKwProg{Fn}{function}{}{}
\DontPrintSemicolon

\Fn{\upsc{ParamGen}(
	 $\varphi_0, \varphi_1, \ldots, \varphi_N$
	 )}{
	  $\paramf$ := $\syn{\top}$;
	 $\ineqTerms_i$ := $\operatorname{conjuncts}(\varphi_i)$ for all $i \in [0..N]$\;
	  \While{$\exists$ unchecked pair $\syn{\splice{\polynomialTerm} \leq \splice{k_i}} \in \ineqTerms_i$, $\syn{\splice{\polynomialTerm} \leq \splice{k_j}} \in \ineqTerms_j$ with $i\neq j$}{
	 	\lIf{$\upsc{UNSAT}(g \cdot i + h = k_i \wedge g \cdot j + h = k_j)$ for $g, h \in \mathbb{Z}$}{\textbf{continue;}}
	 	$g,h$ := \upsc{SAT_MODEL}($g\cdot i + h = k_i \land g\cdot j + h = k_j$)\;
			$\mathit{pk}$ := $\syn{\splice{g}\cdot \paramvar + \splice{h}}$\;
		 	\uIf{$\forall n \in [0..N].\; \varphi_n \Rightarrow \polynomialTerm \leq pk[\paramvar \mapsto n]$}{
		 		 $\paramf$ := $\syn{\splice{\paramf} \land \splice{\polynomialTerm} \leq \splice{pk} }$ \;

			 	$\ineqTerms_n$ := $\{\ineqTerm \in \ineqTerms_n \mid \polynomialTerm \leq pk[\paramvar \mapsto n] \not\Rightarrow \ineqTerm  \}$ for all $n \in [0..N]$
		 	}
	 }

	 \Return $\paramf$ \textbf{if} $\forall i \in [0..N].\; \ineqTerms_i = \emptyset$ \textbf{else} $\bot$
}

\caption{Generalize conjunctions of inequalities.}
\label{alg:gen-poly}
\end{algorithm}

\begin{restatable}{lemma}{lemmaparamgen}
\label{lem:paramgen}
Let $\varphi_0,\ldots,\varphi_N \in \QF{\progvars}$ be formulas that are conjunctions of linear integer inequalities.
If $\textsc{ParamGen}(\varphi_0,\ldots,\varphi_N)$ returns a formula $\paramf \in \QF{\progvars \cup \{\paramvar\}}$ then $\paramf$ is a parametric generalization of $\varphi_0,\ldots,\varphi_N$. That is, $\forall i\in[0..N]. \paramf[\paramvar \mapsto i] \equiv \varphi_i$.
\end{restatable}

Even though Algorithm \ref{alg:gen-poly} assumes that all formulas are in pure linear integer arithmetic, our method can process Booleans and non-linear subexpressions to some extent. Boolean variables can be added to the generalization if they appear in all formulas with the same polarity. Non-linear subexpressions are treated similarly to integer variables and added to the sum on the left-hand side. Thus, they can be matched syntactically, but generalizations that require deeper inspection of the non-linear subexpressions will be missed.
Similarly, generalizations that are themselves non-linear in $t$ cannot be computed using our procedure.
For example, the slice $x + y \leq 0, x + 2\cdot y \leq 1, x + 3 \cdot y \leq 3$ needs the non-linear generalization $x + (t+1) \cdot y \leq \frac{t\cdot(t+1)}{2}$.

To extend the algorithm to formulas in DNF we require that all formulas have the same number of disjuncts.
The algorithm described above can then be applied to individual disjuncts from each of the input formulas.
To determine which disjuncts should be passed to the generalization together we use a heuristic that sorts the disjuncts in each formula using a lexicographic order.

\subsection{Formula Simplification for Generalization}
\label{sub:simplification}

To reduce the size of formulas and make them more amenable to generalization, we use a combination of logic- and geometry-based simplifications as shown in Algorithm \ref{alg:merge-polys}. 
First, the formula is converted to DNF and redundant parts are removed using the algorithm from \cite{DilligDA10}.
For example, the formula $(x \leq 1 \land x \leq 2) \lor x \leq 0$ is simplified to $x \leq 1$.
To keep the size of the intermediate formulas smaller, the conversion to DNF and the redundancy elimination can be interleaved instead of being performed sequentially. Although DNF conversion can blow up in general, interleaving it with redundancy elimination keeps the formulas small in practice.

Next, we treat each disjunct as a polyhedron, which allows us to use the convex hull to merge them.
The convex hull of the union of two polyhedra is again a polyhedron, but it will generally contain more integer points than the union.
Our algorithm iterates over all pairs of polyhedra in the DNF, and merges them if this does not add integer points to the set characterized by the overall formula.

\begin{algorithm}[t!]
\SetAlgoVlined
\SetKwProg{Fn}{function}{}{}
\DontPrintSemicolon

\Fn{\upsc{Simplify}(
	 $\varphi$
	 )}{
	 $\varphi_{dnf}$ := $\operatorname{eliminate\_redundant\_subexpressions}(\operatorname{to\_dnf}(\varphi))$\; 
	 $\mathit{polys}$ := $\operatorname{disjuncts}(\varphi_{dnf})$;
	 $\mathit{failed}$ := $\emptyset$\; 
	 \While{$\exists \psi_1, \psi_2 \in \mathit{polys}. \psi_1 \neq \psi_2 \land (\psi_1, \psi_2) \not\in \mathit{failed}$}{
	 	$\psi_{H}$ := $\operatorname{convex\_hull}(\psi_1 \vee \psi_2)$\; 
	 	\uIf{$ \psi_{H} \Rightarrow \varphi $}{
	 		$\mathit{polys}$ := $(\mathit{polys} \setminus \{\psi_1, \psi_2\}) \cup \{ \psi_{H} \}$\;
	 	}
	 	 \Else{
	 	 	$\mathit{failed}$ := $\mathit{failed} \cup \{(\psi_1, \psi_2)\}$\;
	 	 }

	 }
	 \Return{$\bigvee_{\psi \in \mathit{polys}} \psi$}
}

\caption{Formula simplification.}
\label{alg:merge-polys}
\end{algorithm}

\begin{example}\label{ex:new-pred-motivation}
Consider this alternative representation for the attractor steps of Example \ref{ex:simple-slice}. The formulas are written in DNF without any redundant subformulas.
\[\begin{array}{lll}
	a^2(l_0) & = & x \leq 0 \land y \leq 0 \\
	a^3(l_0) & = & x \leq 1 \land y \leq 0 \lor x \leq 0 \land y \leq 1 \\
	a^4(l_0) & = & x \leq 2 \land y \leq 0 \lor x \leq 1 \land y \leq 1 \lor x \leq 0 \land y \leq 2
\end{array}\] 
Each formula in the sequence has a different number of disjuncts, which prevents us from generalizing the whole formulas. 
Also, none of the slices results in a sound generalization in Algorithm \ref{alg:attractor-with-gen}.
Applying Algorithm \ref{alg:merge-polys} to $a^3(l_0)$ will merge the two disjuncts into the single polyhedron $x\leq 1 \land y \leq 1 \land x+y\leq 1$.
The formula $a^4(l_0)$ is simplified similarly, which then enables the generalization shown in \Cref{ex:simple-slice}.
Note that the predicate $x + y \leq 1$ that enables the generalization does not appear in the symbolic game, but can be discovered by our simplification method.
\end{example}

%% file: experiments.tex
We implemented our generalization approach on top of the synthesis tool \issy~\cite{HeimD25b}, in a prototype called \genissy{}\footnote{The implementation is available at \url{https://github.com/phheim/issy/tree/TACAS27}.}. 
\issy\ supports different symbolic game-solving methods and accepts benchmarks in the form of temporal logic formulas and games.
\genissy{} relies on the following third-party libraries: z3 (5.1.0)~\cite{MouraB08}, pplpy (0.9.0)~\cite{BagnaraHZ08}, and spot (2.12.2)~\cite{Duret-LutzRCRAS22}.
The implementation extends the method we presented with the following heuristics. 
Slices are of length 3, with a maximum distance of $2$ between their elements.
The bound $m$ on the number of steps for the check in \gencex\ increases over time, and is capped at 6.
The computed macro steps can have up to 2 parameters.

In addition to our new method described in \Cref{sec:attractor-gen}, we include three additional configurations in our evaluation.
\genissyNoNest{} disables macro steps.
In \genissyAccel{} acceleration is enabled in addition to generalization. After each attractor step the implementation decides whether to try generalization, acceleration, or neither. This is decided based on the number of updates of the computed attractor at the given location since the last acceleration or generalization (for deciding to generalize), or since the start of the computation (for acceleration).
\genissyNoGen{} uses only acceleration, but includes the new simplification techniques from \Cref{sub:simplification} and other changes such as an improved program extraction.
Together, these configurations allow us to evaluate the impact of the different components of our method.

We compare our method to three tools from the literature: \issy{} in its latest version from \cite{HeimD26}, \sweap~\cite{AzzopardiSPS25,AzzopardiSP26}, and \muval~\cite{UnnoTGK23}. \sweap{} has its own specification format of program arenas with LTL objectives, and similarly to \issy{} supports various specification formats. \muval{} accepts inputs only in the form of fixpoint equations. As in \cite{HeimD25b}, we do not use the prototypes from \cite{SamuelDK21,SamuelDK23,RodriguezS24,RodriguezS23,RodriguezGS24,ChoiFPS22,FarzanK18} as they are either unavailable, not usable, or outperformed by the state of the art. We do not include the tools from \cite{HeimD24,SchmuckHDN24,HeimD25} as they are integrated in the latest version of \issy. Similarly to \cite{AzzopardiSP26}, we omit \cite{MaderbacherB22,RodriguezGS25} as these tools do not have any acceleration techniques and are outperformed by \issy~\cite{HeimD25b,HeimD26}.\looseness=-1

\paragraph{Benchmarks}
We use a total of 281 benchmarks from the literature --- the subset of the benchmarks used in~\cite{HeimD26,MaderbacherB26} that do not feature reals (which are currently not supported by our generalization method, or by \sweap{}).
Of these, 40 are \emph{rpg} benchmarks from \cite{HeimD24,SchmuckHDN24}, 54 are \emph{tslmt} benchmarks from \cite{MaderbacherB22,HeimD25,NeiderT16}, 15 are \sweap{} program benchmarks from \cite{AzzopardiSPS25}, 41 are $LTL^T$ benchmarks from \cite{RodriguezGS25,RodriguezS23}, and 131 are \issy{} benchmarks from \cite{HeimD25b,HeimD26,MaderbacherB26}.
Where possible, we use the format each benchmark was originally written in and let each tool handle the translation into its internal format on its own; where this is not possible, we use automatic translations as in~\cite{HeimD26}.
In addition to the benchmarks from the literature we created 38 new benchmarks (in \issy{} format) that are challenging to solve and highlight the advantages of the new generalization approach.
These benchmarks require ranking arguments that combine variables in ways that cannot be easily inferred from the game graph.
Some benchmarks also need reasoning over nested loops.
Thus, the total number of benchmarks we used is 319. They feature safety, reachability, Büchi, and parity winning conditions.

\begin{figure}[t!]
	\begin{subfigure}[b]{0.495\textwidth}
	\includegraphics[width=\textwidth]{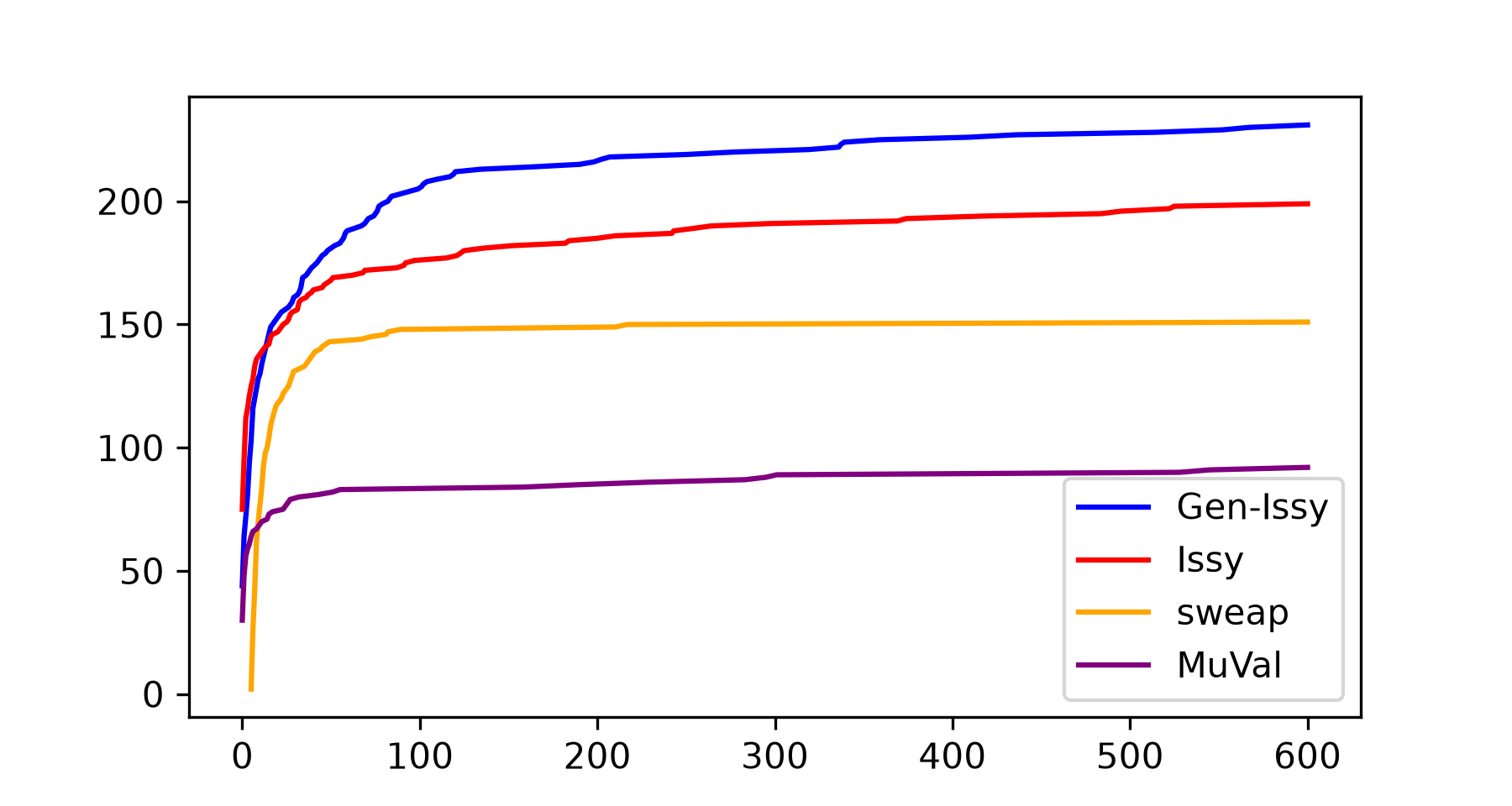}
    \end{subfigure}
    \begin{subfigure}[b]{0.495\textwidth}
	\includegraphics[width=\textwidth]{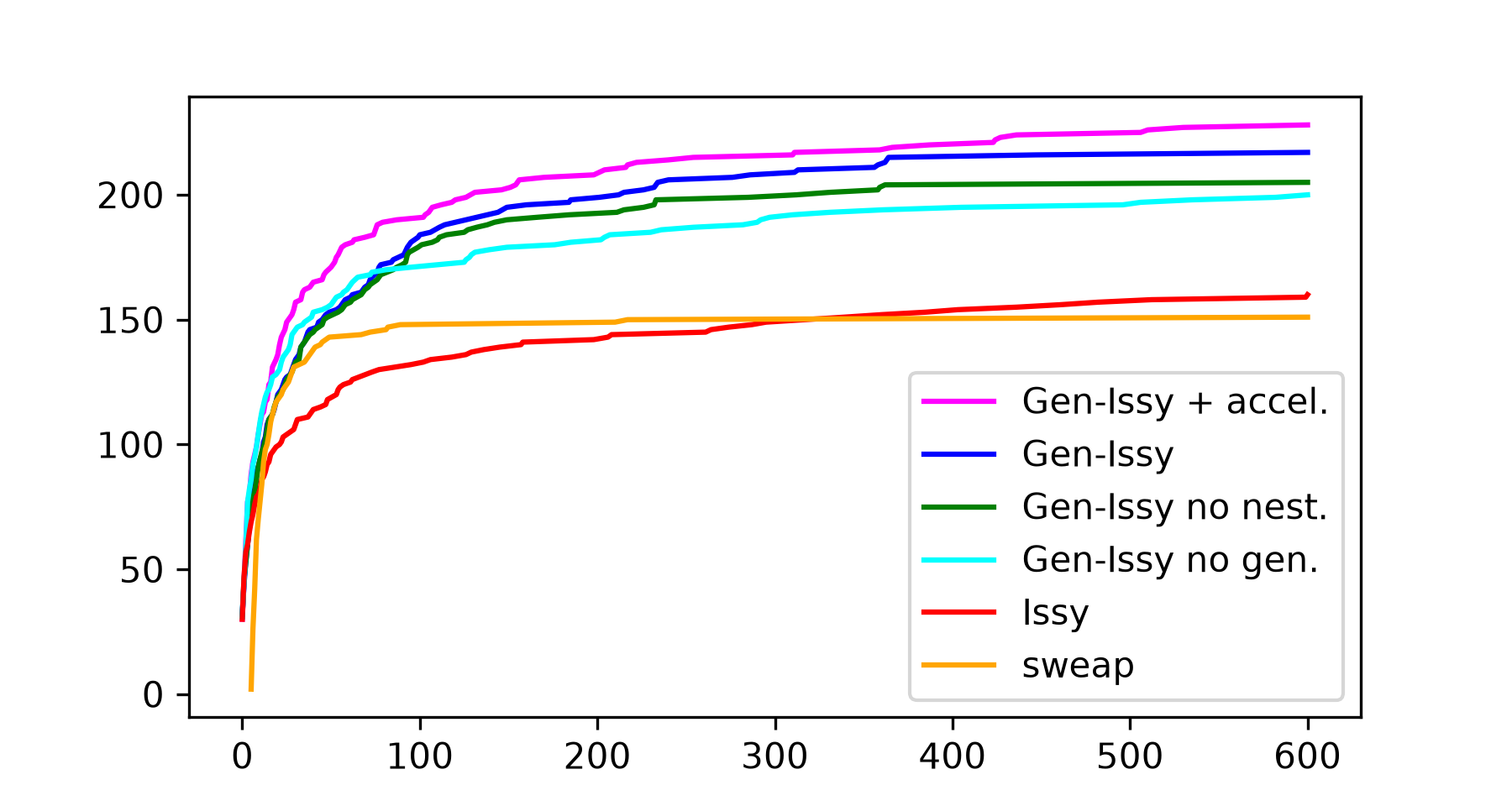}
    \end{subfigure}
    \begin{subfigure}[b]{0.49\textwidth}
	\begin{center}

	\begin{tabular}{ l | c  c | c  c }
	Name                 & Sol   & Un    & TO    & NR    \\
	\hline
	\genissy             & 230   & 47    & 87    & 2     \\
	\issy                & 198   & 2     & 117   & 4     \\
	\sweap               & 150   & 16    & 23    & 146   \\ 
	\muval               & 91    & 3     & 133   & 95    \\
	
	\end{tabular}
	\caption{Realizability Checking}\label{fig:real-results}
	\end{center}
    \end{subfigure}
    \begin{subfigure}[b]{0.49\textwidth}
	\begin{center}
	\begin{tabular}{ l | c  c | c  c }
	Name                     & Sol   & Un    & TO    & NR    \\
	\hline
	\genissy                 & 216   & 9    & 101   & 2     \\
	\genissyAccel            & 227   & 0    & 88    & 4     \\
	\genissyNoNest           & 204   & 0    & 113   & 2     \\
	\genissyNoGen            & 199   & 0    & 115   & 5     \\
	\issy                    & 159   & 1    & 144   & 16    \\
	\sweap                   & 150   & 20   & 23    & 146   \\ 
	\end{tabular}
	\caption{Synthesis}\label{fig:synt-results}
	\end{center}
    \end{subfigure}
    \caption{Experimental results on $319$ benchmarks, \textbf{Sol}ved, \textbf{Un}iquely solved, \textbf{T}ime \textbf{O}ut, \textbf{N}o\textbf{R}esult (MO/err.). The plots show the solved benchmarks within time in seconds.}
\end{figure}

\paragraph{Results}
All experiments were performed on an AMD EPYC processor with 2 cores, 8\,GB of memory, and a 10-minute wall-clock time-out per run.
We performed separate evaluations for realizability checking and synthesis.
Figure \ref{fig:real-results} shows the results for realizability checking on all 319 benchmarks. \sweap{} does not include a separate realizability checking mode; it always produces a program when a specification is realizable; we still include it in this category.
We include only the default configuration of \genissy{} here; the other variants are evaluated with synthesis enabled, which is the harder problem.
In our second evaluation we enable synthesis for all tools that support it. \muval{} is not included, because it cannot generate programs. The results are shown in Figure \ref{fig:synt-results}.
This evaluation contains the three additional configurations of \genissy{}.

\paragraph{Discussion}
For realizability checking, \genissy{} is able to solve 230 benchmarks out of all 319, which is considerably more than the existing tools. \genissy{} is able to solve 47 benchmarks that none of the other tools from the literature can solve in the given time and memory budget. This includes 33 of the new benchmarks, but also 14 benchmarks from the literature from 7 different publications. When looking only at the 281 benchmarks from the literature, \genissy{} solves 192 whereas \issy{}, the best existing tool, solves 196. This demonstrates that our new approach is competitive on existing benchmarks and brings major advantages for the new benchmarks.

For synthesis, all \genissy{} variants clearly outperform the existing tools from the literature. They solve between 199 and 227 benchmarks, whereas \issy{} and \sweap{} only manage to solve 159 and 150 benchmarks, respectively.
\genissyNoGen{} greatly improves the synthesis performance of \issy{}, but it still lags behind the generalization methods.
\genissy{} manages to solve 12 more benchmarks than \genissyNoNest{}, demonstrating the effectiveness of nested generalizations for handling complex loop structures.
Generalization and acceleration are to some extent complementary, and our hybrid approach \genissyAccel{} is able to capitalize on the different strengths of the two approaches resulting in the best overall performance.

%% file: conclusion.tex
We presented a framework for inductive generalization in attractor computations.
It finds patterns in sequences of steps of an attractor computation and uses these to infer infinite state sets that can be added to an attractor.
Our evaluation shows that the new method performs comparably to the state of the art on existing benchmarks and brings considerable benefits for benchmarks requiring more intricate ranking arguments.
The generalization algorithm presented in \Cref{sec:gen-compute} is specialized to linear integer arithmetic; in the future we plan to extend this to other theories.
We plan to further improve the program extraction of our tool, especially for nested generalization, where dead code is generated for generalizations that have been subsumed by macro steps.
\genissyAccel{}, which interleaves generalization and acceleration, shows the potential of combining these two techniques. We think a more deeply integrated approach, where acceleration is used in the construction of generalizations and vice versa, can be beneficial.

%% file: appendix-slices.tex
For a given slice length $N+1$, there is in general an infinite number of possible slices. The procedure $\slices$ from \Cref{sec:attractor-gen} defines a finite space of slices to explore by considering a DNF representation of each of the input formulas $\qelim(\psi_0),\ldots,\qelim(\psi_K)$ (in Algorithm~\ref{alg:attractor-with-gen} the iterates $a^{n - B}(l_g),\ldots,a^n(l_g)$) and constructing (1) the slices whose elements are among these formulas and (2) slices whose elements are  disjuncts of the respective formula.
Note that since we apply quantifier elimination to the formulas $\psi_0,\ldots,\psi_K$, the elements of the slices generated by $\slices$ are all quantifier-free formulas, which  facilitates generalization.

Among all slices, some that have certain properties can be more likely to correspond to attractor computation steps that can be generalized. In the following, we illustrate such situations with examples, and discuss whether and how we consider these criteria.

In \Cref{sec:attractor-gen} we defined $k$-slices, in which $k$ is the distance between the slice elements in the sequence of iterates of the attractor computation. The next example illustrates a situation in which we need a value of $k$ greater than $1$ in order to find a generalization.
 
\begin{example}\label{ex:skip-slice}

\begin{figure}[b!]
    \begin{subfigure}[b]{0.34\textwidth}
         \centering
         \input{example-skip}
        \caption{$\symgame_3$}\label{fig:game-skip}
    \end{subfigure}
      \begin{subfigure}[b]{0.2\textwidth}
        \centering
        \input{example-no-subset}
        \caption{$\symgame_4$}\label{fig:game-no-subset}
    \end{subfigure}
         \begin{subfigure}[b]{0.44\textwidth}
            \centering           
       \[\begin{array}{lll}
       		a^1(l_0) & = & \bot\\
       		a^2(l_0) & = & x = 0\\
       		a^3(l_0) & = & x = 0 \lor x = 2 \\
       		a^4(l_0) & = & x = 0 \lor x = 2 \lor x = 4 \\
       		 & \ldots & \\
         \end{array}\] 
	\caption{Attractor computation for $\symgame_4$.}\label{fig:attr-steps-no-subset}
    \end{subfigure}
\caption{Symbolic game structures (with no inputs for the sake of simplicity) demonstrating the need for $k$-slices with $k > 1$ and for considering slices with no subset relation between their elements. In $\symgame_3$  we need $2$-slices to find a  generalization. In $\symgame_4$, the slice $x=0,x=2,x=4$ has a non-trivial generalization.}\label{fig:example-skip}
\end{figure}
Consider the symbolic game structure $\symgame_3$ shown in \Cref{fig:game-skip}. 
Here, none of the integer program variables $x$ or $y$ decreases in every single step. Concretely,
for the first several steps of the symbolic attractor computation we have
\[
\begin{array}{lll}
a^2(l_0)  =  x \leq 0 \vee y \leq 0 
       		 & \phantom{\ldots} & 
a^3(l_0)  =  x \leq 0 \vee y \leq 2 \\
a^4(l_0)  =  x \leq 1 \vee y \leq 2 
       		 & \phantom{\ldots} & 
a^5(l_0)  =  x \leq 1 \vee y \leq 3 \\
a^6(l_0)  =  x \leq 2 \vee y \leq 3 
       		 & \phantom{\ldots} & 
a^7(l_0)  =  x \leq 2 \vee y \leq 4 \\
       		 &  &
\end{array}
\]
If we consider the formulas $a^{i}(l_0)$ or their disjuncts as elements of the constructed slices, none of the resulting $1$-slices gives us a parametric generalization.
On the other hand, taking the $2$-slice  
$\varphi_0 := x \leq 0,\;
 \varphi_1 := x \leq 1,\;
 \varphi_2 := x \leq 2$ from
$a^{2}(l_0), a^{4}(l_0)$ and $a^{6}(l_0)$, respectively, yields the parametric generalization 
$x \leq t$.
The condition of \Cref{lem:sound-gen} is then satisfied with $d = a^2$  and number of steps $m = 2$.
\end{example}

In some cases, slices where $\sema{\varphi_0} \subseteq \sema{\varphi_1} \subseteq \ldots \subseteq \sema{\varphi_N}$  lend themselves better to generalization. An example for this is the slice we considered in \Cref{ex:skip-slice}, where slices like $x \leq 0, y \leq 2, x \leq 2$ do not generalize. In other cases, as shown below, we need to consider slices without this property.

\begin{example}\label{ex:no-subset-rel}
\Cref{fig:game-no-subset} depicts a symbolic game structure $\symgame_4$, in which the target location $l_1$ can be reached only if the initial value of $x$ is non-negative and even.
The first steps of the symbolic attractor computation are shown in \Cref{fig:attr-steps-no-subset}, where we see that the number of disjuncts is growing.
For that reason, there is no clear way to find a parametric generalization for the slice $a^2(l_0),a^3(l_0),a^4(l_0)$. 
However, if we consider the slice $x=0,x=2,x=4$, for which the elements are not in a subset relation, we obtain the parametric generalization $x = 2\cdot t$.
Moreover, the resulting inductive generalization is
$\genf :=  \qelim(\exists \paramvar. \paramvar \geq 0 \land x = 2\cdot t) \equiv x \geq 0 \land (x\mod 2)=0$.
\end{example}

One natural $k$-slice is the sequence $d(l)$, $\sattrN{p}{k}{d}(l),  \ldots ,$ $\sattrN{p}{N \cdot k}{d}(l)$. However, in situations like  \Cref{ex:no-subset-rel} above,  other slices allow us to easily find parametric generalizations, while the ``maximal'' slice consisting of the attractor formulas does not.

As we saw above, to guarantee the soundness of attractor generalization, we check in condition (\ref{eq:condition}) an enforcement relation between instances of the parametric generalization.
One question is whether it is meaningful to restrict the slices under consideration to those that already satisfy this relation for $i \in [0 .. N-1]$.  
Checking this criterion prior to obtaining a parametric generalization can, however, cause unnecessary overhead in case we fail to obtain a parametric generalization. 
Thus, in our attractor generalization procedure we consider slices for which we do not require any relations between the individual elements of the slice.

%% file: example-skip.tex
\begin{tikzpicture}[->,>=stealth',shorten >=1pt,auto,node distance=2.5cm, initial text=, scale=0.8]
  \tikzstyle{every state}=[fill=none,draw=black,text=black,inner sep=1.5pt, minimum size=12pt,thick]

   \node[state, initial left] (l)     {$\mathit{l_0}$};
   \node[state, accepting] (d) [right of=l] {$\mathit{l_1}$};

  \path (l) edge[loop above]  node[, xshift=.5cm] {$x' = y - 2 \land y' = x + 1$} (l);
  \path (l) edge  node[below] {$x \leq 0 \vee y \leq 0$} (d);
  \path (d) edge[loop above]  node {$\top$} (d);
\end{tikzpicture}

%% file: example-no-subset.tex
\begin{tikzpicture}[->,>=stealth',shorten >=1pt,auto,node distance=2.5cm, initial text=, scale=0.8]
  \tikzstyle{every state}=[fill=none,draw=black,text=black,inner sep=1.5pt, minimum size=12pt,thick]

   \node[state, initial left] (l)     {$\mathit{l_0}$};
   \node[state, accepting] (d) [right of=l,xshift=-1cm] {$\mathit{l_1}$};

  \path (l) edge[loop above]  node {$x' = x - 2$} (l);
  \path (l) edge  node[below] {$x = 0$} (d);
  \path (d) edge[loop above]  node {$\top$} (d);
\end{tikzpicture}

%% file: appendix-proofs-sec-3.tex
\lemmasoundgen*
\begin{proof}
We prove by induction on $i \in \Nat$ that 
$\{(l,\assmt{x}) \in \states \mid \assmt{x} \in \sema{\paramf[\paramvar \mapsto i]}\}\subseteq
 \attr{p}{\sema{d}}$.

For $i=0$ this follows directly from the assumption.
Now, suppose that the claim holds for all $j \leq i$. 
Let $d_i := d[l \mapsto \bigvee_{j \le i} \paramf[t \mapsto j] \vee d(l)]$.
By the induction hypothesis and since  $\sema{d} \subseteq \attr{p}{\sema{d}}$,
we have $\sema{d_i} \subseteq \attr{p}{\sema{d}}$.
By condition (\ref{eq:condition}), 
$\sema{\paramf[t \mapsto (i+1)]}\subseteq
 \sema{\sattrN{p}{m}{d_i}(l)}$.
Since 
$\{(l,\assmt{x}) \in \states \mid \assmt{x} \in \sema{\sattrN{p}{m}{d_i}(l)}\} 
 \subseteq \attr{p}{\sema{d_i}}$,
 \Cref{lem:sound-attr-ext} (with $d_i$ in place of $d$ and $d$ in place of $\mathit{target}$) yields
$\{(l,\assmt{x}) \in \states \mid \assmt{x} \in \sema{\paramf[\paramvar \mapsto (i + 1)]}\} \subseteq \attr{p}{\sema{d}}$.
  
Finally,
$\sema{\genf} = \bigcup_{i \in \Nat} \sema{\paramf[\paramvar \mapsto i] }$ and
$\{(l,\assmt{x}) \in \states \mid \assmt{x} \in \bigcup_{i \in \Nat} \sema{\paramf[\paramvar \mapsto i] }\}
 \subseteq \attr{p}{\sema{d}}$.
\qed
\end{proof}

\lemmamacroapplication*
\begin{proof}

Without loss of generality $\paramvar \notin \paramvars'$ (otherwise we rename the bound variable $\paramvar$ in $\exists \paramvar.\, \paramvar \geq 0 \wedge \paramf$), and we extend $f$ to $\mathit{FOL}(\mathbb{X} \cup \paramvars)$ by leaving $\paramvar$ unchanged.

We will prove by induction on $i \in \Nat$ that for every $i \in \Nat$  it holds that
\[\{(l_{\macro},\assmt{x}) \in \states_{\symgame'} \mid 
\assmt{x} \in  \sema{f(\paramf[\paramvar \mapsto i]) \land \Delta(T')} \}\subseteq 
\attr{\symgame',p}{\sema{d}}.\]

If this is the case, then we have that 
\[\begin{array}{ll}
& \sema{f(\qelim(\exists \paramvar. \paramvar \geq 0 \land \paramf))\land \Delta(T')} \\
= &\sema{\qelim(\exists \paramvar. \paramvar \geq 0 \land f(\paramf))\land \Delta(T')} \\
= &\bigcup_{i\in \Nat} \sema{f(\paramf[\paramvar \mapsto i])\land \Delta(T')}
\end{array}\]
and 
$\{(l_{\macro},\assmt{x}) \in \states_{\symgame'}\mid \assmt{x} \in \bigcup_{i\in \Nat} \sema{f(\paramf[\paramvar \mapsto i])\land \Delta(T')}\}
\subseteq \attr{\symgame',p}{\sema{d}}$,
which is what we need to show.

For the base case we have 
\[\sema{f(\paramf[\paramvar \mapsto 0])\land \Delta(T')} \subseteq \sema{d(l_{\macro})}\]
and
\[\{(l_{\macro},\assmt{x}) \in \states_{\symgame'}\mid \assmt{x} \in \sema{d(l_{\macro})}\}
 \subseteq
\attr{\symgame',p}{\sema{d}},\] and thus the claim holds for $i=0$.
Suppose that the claim holds for all $j < i+1$.

Since the parameters in $T$ are not modified by any transition of $\extgame(\symgame, T)$, condition~(\ref{eq:condition-macro}) holds for every fixed value of $t$; instantiating $t$ with $i \geq 0$ and using
$\lowerf(\paramf)[t \mapsto i] \equiv \bigvee_{j \leq i} \paramf[t \mapsto j]$ gives the corresponding inclusion for the target $\bigvee_{j \leq i}\paramf[t\mapsto j]$. 
Since $f$ maps into $T'$, every valuation of $T'$ satisfying $\Delta(T')$ induces, via $f$, a valuation of $T\setminus\{t\}$ satisfying $\Delta(T\setminus\{t\})$. Hence, applying the substitution $f$, and noting that only
states satisfying $\Delta(T')$ are relevant for the attractor in
$\symgame'$ (they form its domain), we obtain

\[
\begin{array}{l}
\{(l_{\macro},\assmt{x}) \in \states_{\symgame'} \mid \assmt{x} \in 
\sema{f(\paramf[\paramvar \mapsto (i+1)])\land \Delta(T')}\} \subseteq \\
\attr{\symgame',p}{\sema{(\lambda l.\bot)[l_{\macro} \mapsto \Delta(T')\land \bigvee_{j \leq i}f(\paramf[\paramvar \mapsto j])]}}.
\end{array}
\]

Let $d_i := (\lambda l.\bot)[l_\macro \mapsto \Delta(T') \wedge \bigvee_{j \le i} f(\theta[t \mapsto j])]$,
so that the right-hand side of the inclusion above is
$\attr{\symgame',p}{\sema{d_i}}$.
By the induction hypothesis, for every $j \le i$ we have
$\{(l_\macro, \assmt{x}) \in \states_{\symgame'} \mid \assmt{x} \in \sema{f(\theta[t \mapsto j]) \wedge \Delta(T')}\}
  \subseteq \attr{\symgame',p}{\sema{d}}$,
and hence
$\sema{d_i} \subseteq \attr{\symgame',p}{\sema{d}}$.
Applying \Cref{lem:sound-attr-ext} to $\symgame'$, with
$\varphi := f(\theta[t \mapsto (i+1)]) \wedge \Delta(T')$,
$d_i$ in place of $d$, and $d$ in place of $\mathit{target}$, we obtain
\[
  \{(l_\macro, \assmt{x}) \in \states_{\symgame'} \mid \assmt{x} \in \sema{f(\theta[t \mapsto (i+1)]) \wedge \Delta(T')}\}
  \subseteq \attr{\symgame',p}{\sema{d}}.
\]
This establishes the claim for $i+1$ and completes the proof. \qed

\end{proof}

\lemmamacronesting*
\begin{proof}
We show by induction on $\macroNestingIdx$ that every pseudo macro step of level at most $\macroNestingIdx$ is a macro step. 
Let $\mu = (l_{\macro},T,t,\theta)$ be of level at most $\macroNestingIdx$, with $m$ and $M$ as in the definition ($M = \emptyset$ if the level is $0$). By the induction hypothesis, all elements of $M$ (which have level less than that of $\mu$) are macro steps. Hence, by induction on $m$, using that the states added by
$\cpreX{\extgame(\symgame,T),p}$ are contained in the attractor by definition, and that, since all elements of $M$ are macro steps, the states added by
$\mpreX{\extgame(\symgame,T),p}$ are contained in it by \Cref{lem:macro-application} (together with \Cref{lem:sound-attr-ext}), we have

$\begin{array}{l}
\{(l_{\macro},\assmt{x}) \in \states_{\extgame(\symgame, T)} \mid \\\qquad\qquad\qquad
\assmt{x} \in \sema{\Delta(T) \wedge \sattrN{\extgame(\symgame, T),p}{m}{
(\lambda l.\bot)[l_{\macro} \mapsto \lowerf(\theta)], M}(l_{\macro})}\} \subseteq
\\
\attr{\extgame(\symgame,T),p}{\sema{
(\lambda l.\bot)[l_{\macro} \mapsto \lowerf(\theta)]}}.
\end{array}
$

Together with the condition in the definition of level-$n$ pseudo macro steps, this implies that condition (\ref{eq:condition-macro}) holds for $\macro$.\qed
\end{proof}

\lemmasoundgenmacros*
\begin{proof}
Let $\symgame' := \extgame(\symgame,\{\paramvar\})$ and
$d' := d[l \mapsto \lowerf(\paramf) \vee d(l)]$.
 
All states satisfying 
$t \ge 0$ that are added by $\cpreX{\symgame',p}$ and
$\mpreX{\symgame',p}$ in the bounded computation are contained in
$\attr{\symgame',p}{\sema{d'}}$, by 
\Cref{lem:macro-application} and \Cref{lem:sound-attr-ext}. 
Hence, (\ref{eq:condition-macros}) implies
$\{(l,\assmt{x})\in \states_{\symgame'}  \mid \assmt{x} \in \sema{t \ge 0 \wedge \paramf[t \mapsto (t+1)]}\}
\subseteq
\attr{\symgame',p}{\sema{d'}}$.

Let $i \in \Nat$. 
Since $t$ is not modified by any transition of $\symgame'$,
the states of $\attr{\symgame',p}{\sema{d'}}$ with $t = i$ are exactly the
states of $\attr{\symgame,p}{\sema{\lambda l'. d'(l')[t \mapsto i]}}$, 
and 
$\lowerf(\paramf)[\paramvar \mapsto i] \equiv 
\bigvee_{j \le i}\paramf[t \mapsto j]$. 
Hence, for every $i \in \Nat$ we have
$\{(l,\assmt{x}) \in \states \mid \assmt{x} \in \sema{\paramf[t \mapsto (i+1)]}\} \subseteq
 \attr{\symgame,p}{\sema{d[l \mapsto \bigvee_{j \le i}\paramf[\paramvar \mapsto j] \vee d(l)]}}$. 
The claim follows by the same induction on $i$ as in the
proof of \Cref{lem:sound-gen}, using this inclusion in place of the one obtained there from condition (\ref{eq:condition}).
\qed
\end{proof}

%% file: appendix-proof-sec-4.tex
\lemmaparamgen*
\begin{proof}
Algorithm \ref{alg:gen-poly} preserves the invariant 
$\forall i\in[0..N]. \bigwedge_{c \in C_i} c \land \paramf[\paramvar \mapsto i] \equiv \varphi_i$. It holds initially, because $\bigwedge_{c \in C_i} c = \varphi_i$ and $\paramf = \top$.
An iteration of the loop preserves the invariant.
Any inequality $q \leq \mathit{pk}$ added to $\paramf$ satisfies $\forall i \in [0..N]. \varphi_i \Rightarrow q \leq \mathit{pk}[\paramvar \mapsto i]$.
All inequalities removed from $C_i$ are implied by $q \leq \mathit{pk}[\paramvar \mapsto i]$. Thus for all $i$, $\bigwedge_{c \in C_i} c \land \paramf[\paramvar \mapsto i]$ is equivalent to its value after the loop iteration.
On successful termination for all $i$, $C_i = \emptyset$, thus $\bigwedge_{c \in C_i} c = \top$ and the invariant is equivalent to $\paramf[\paramvar \mapsto i] \equiv \varphi_i$.
Thus the algorithm's result is sound.
\qed
\end{proof}

%% file: appendix-synthesis.tex
So far we described how inductive generalization can be used in the iterative attractor computation to help reach a fixpoint. What remains is to explain how to account for the use of generalization when extracting a program for Player $\sys$ to reach $\mathit{target}$ from any state in the attractor.
If the computation of the attractor consists only of plain $\cpresys$ steps, the program can be constructed from the consecutive steps $a^n$ and $a^{n+1} = a^n \vee \cpre{\mathcal G,\sys}{a^n}$. Concretely,  this requires synthesizing a function that maps every state $(l,\assmt{x}) \in \sema{a^{n+1}} \setminus \sema{a^{n}}$ and valid input to a location $l'$ and assignment $\assmt{x}'$ such that there is a respective transition to $(l',\assmt{x}')$ in the symbolic game structure $\symgame$ and $(l',\assmt{x}') \in \sema{a^n}$. Such a function exists due to the definition of $\cpre{\mathcal G,\sys}{\cdot}$, and can be obtained by computing Skolem witnesses for existential quantifiers.

For an inductive generalization step in \textsc{AttractorGeneralization}, the resulting program is more complex. 

Consider a step $a^n(l_g)$ := $a^n(l_g) \lor \textsc{Generalize}(\symgame, \sys, a^{n-B},\ldots,a^n, l_g,M)$ for some location $l_g \in \Loc$ and let $\paramf$ be the parametric generalization for which $\textsc{Generalize}$ succeeded.
If $\textsc{Generalize}$ returned a bounded generalization, the same construction applies with $\paramvar$ restricted to $\paramvar < i_{\mathit{bound}}$.
Due to \Cref{lem:sound-gen-macros}, we know that from every state $(l_g,\assmt{x})$ such that $\assmt{x} \in \sema{\textsc{Generalize}(\symgame, \sys, a^{n-B},\ldots,a^n, l_g,M)}$ and $\assmt{x} \not\in \sema{a^n(l_g)}$, there exists a strategy for Player $\sys$ to enforce reaching $a^n$. More concretely, for every $i \in \Nat$ and every state $(l_g,\assmt{x})$ such that  
$\assmt{x} \in \sema{\paramf[\paramvar \mapsto (i+1)]} \setminus
\sema{\bigvee_{j \leq i}\paramf[\paramvar \mapsto j]}$
there is a strategy to enforce reaching either a state $(l_g,\assmt{x}')$ with $\assmt{x}' \in \sema{\bigvee_{j \leq i}\paramf[\paramvar \mapsto j]}$ or a state in $a^n$.
Thus, the resulting program consists of a loop executed starting in a state $(l_g,\assmt{x})$ such that $\assmt{x} \in \sema{\textsc{Generalize}(\symgame, \sys, a^{n-B},\ldots,a^n, l_g,M)}$ that will be iterated until a state in $a^n$ is reached.
The loop body is a sub-program that enforces for each $i$ reaching $a^n[l_g \mapsto \bigvee_{j \leq i}\paramf[\paramvar \mapsto j] \vee a^n(l_g)]$ from 
$\paramf[\paramvar \mapsto (i+1)]$ in at most $m$ steps.
When $m=1$, the sub-program is an update of $\mathit{pc}$ and the variables, determined by computing instances for Skolem symbols, similarly to plain $\cpreX{\sys}$ steps.
The key difference in comparison to the construction of programs for concrete steps arises from the presence of the parameter variable $\paramvar$, which should not appear in the resulting program.

To achieve this, we construct a program of the shape shown in
\Cref{fig:program}. Its conditions $\mathit{cond}_i$ select, for the current state, the least value $t^*$ of $t$ for which the state belongs to $d^m$, and the level $i$ of the state for $t^*$. Since $t^*$ is uniquely determined by the state, the universal quantifier over $t$ can be moved after the existential quantifiers for the next-state variables, and the resulting Skolem functions do not depend on $t$. Each iteration of the loop decreases the pair $(t^*, i)$ lexicographically: the move leads into $d^{i-1}$ for the same value $t^*$, and a state in $d^0(l_g)$ outside $a^n(l_g)$ satisfies $\theta[t \mapsto t']$ for some $1 \le t' \le t^*$, hence belongs to $d^m$ for $t' - 1 < t^*$ by condition (\ref{eq:condition-macros}).

\begin{figure}[t!]
    \begin{subfigure}[t]{0.44\textwidth}
         \centering
          \input{prog-listing.tex}
        \end{subfigure}
        \hfill
      \begin{subfigure}[t]{0.54\textwidth}
        \vspace{.5cm}
        For $i \in [1..m]$, $l \in \Loc$, and $T = \{t\}$
        \begin{itemize}
        \item $d^i$ is the $i$-th iterate of the $m$-step symbolic attractor computation, with $d^0$ its target:
        \[d^0 := a^n[l_g \mapsto \Lambda(\theta) \vee a^n(l_g)]\]
        \[d^i := \sattrN{\extgame(\symgame,T),\sys}{i}{d^0,M}\]
        \item We define
        
        $\begin{array}{lll}\mathit{lev}^i(l) &  := &t \ge 0 \wedge d^i(l) \wedge \neg d^{i-1}(l)\\ & \wedge &
  \forall t'.\,(0 \le t' < t) \to \neg d^m(l)[t \mapsto t']\end{array}$
        \item $\mathit{cond}_i := \mathsf{formula}(\lambda l.\,\qelim(\exists \paramvars.  \mathit{lev}^i(l) \land \cpre{\extgame(\symgame,T),\sys}{d^{i-1}}(l)))$
        \item $\mathit{assign}_{i,l}$ is a conditional assignment to $\mathit{pc}$ and $\progvars$ obtained by Skolemization of $\mathit{pc}'$ and $\progvars'$ in 
  \[
  \begin{aligned}
    &\forall \mathbb{X}\,\forall \mathbb{I}.\ \mathit{ValidIn}(l) \to
     \exists pc'\,\exists \mathbb{X}'\,\forall \paramvars.\ (\mathit{lev}^i(l) \\& \qquad\quad\qquad\land \cpre{\extgame(\symgame,T),\sys}{d^{i-1}}(l)) \to {}\\
    &\quad \textstyle\bigvee_{l' \in L} \big(pc' = l' \wedge \mathit{ValidTr}(l,l')
      \wedge \\
    &\hspace{40pt} d^{i-1}(l')[\mathbb{X} \mapsto \mathbb{X}']\big).
  \end{aligned}
  \]
        \end{itemize}           
        where $\mathsf{formula}$ transforms a symbolic state into a formula using the program
counter variable $pc$ with range $[1..|L|]$.
    \end{subfigure}
\caption{Extracted program for generalization step.}\label{fig:program}
\end{figure}

When macro steps are used in the computation of $d^i$, the levels $\mathit{lev}^i(l)$ are split into states added by $\cpre{\extgame(\symgame,\paramvars),\sys}{d^{i-1}}$, which are handled as in \Cref{fig:program}, and states added by $\mpreX{\extgame(\symgame,\paramvars),\mathit{Sys}}(d^{i-1},\{\macro\})$ for some macro step $\macro = (l_\macro,\paramvars_\macro,\paramvar_\macro,\paramf_\macro) \in M$ with parameter mapping $f : \paramvars_\macro \setminus \{\paramvar_\macro\} \to \paramvars$.

For each macro step $\macro$, a sub-program is added to the loop body, which is constructed like the one for generalizations, with some modifications.
The condition for entering the sub-program (line 1) is replaced by \[\mathsf{formula}(\lambda l.\,\qelim(\exists \paramvars. \mathit{lev}^i(l) \land \mpreX{\extgame(\symgame,T),\sys}(d^{i-1}, \{\macro\})(l)))\]
where $\mathit{lev}^i$ is from the outer generalization. This defines the states for which the macro step was used to establish the outer generalization.
The inner loop is adapted such that $\paramvars_\macro$, $\paramvar_\macro$ and $\paramf_\macro$ take the roles of $\paramvars$, $\paramvar$ and $\paramf$, and $a^n$ is replaced with $(\lambda l.\bot)[l_\macro \mapsto \Delta(\paramvars) \wedge f(\paramf_\macro[\paramvar_\macro \mapsto 0])]$, which is contained in $d^{i-1}$ by the side condition of $\mpreX{}$.
The levels of the macro step's loop are defined using its decreasing parameter $t_{\macro}$.
Additional parameters remain constant during the execution and are not required to determine the right level.
Since $T$ and $T_{\macro}$ are quantified universally after $\progvars'$, the resulting assignments do not depend on the parameters, which therefore need not be known by the program.
A nested loop constructed in this way enforces reaching the outer loop's $d^{i-1}$ for any state in $\mathit{lev}^i$ added by $\macro$.
Deeper nestings of macro steps are handled the same way, with each nesting adding an additional nested loop.

%% file: prog-listing.tex
\definecolor{codegray}{rgb}{0.5,0.5,0.5}
\definecolor{codepurple}{rgb}{0.58,0,0.82}
\definecolor{backcolour}{rgb}{0.95,0.95,0.92}

\lstdefinestyle{mystyle}{
    backgroundcolor=\color{backcolour},   
    commentstyle=\color{codegray},
    keywordstyle=\color{blue},
    numberstyle=\tiny\color{codepurple},
    basicstyle=\linespread{0.9}\ttfamily\footnotesize,
    breakatwhitespace=false,         
    breaklines=true,                 
    captionpos=b,                    
    keepspaces=true,                 
    numbers=left,                    
    numbersep=5pt,                  
    showspaces=false,                
    showstringspaces=false,
    showtabs=false,                  
    tabsize=4,
    morecomment=[l]{//},
morecomment=[s]{/*}{*/},
basewidth = {.47em}
}

\lstset{style=mystyle,  morekeywords={read, inputs, formula}}

\begin{lstlisting}[label=lst:example,escapeinside={@}{@}] 
if(formula(@$(\lambda l.\bot)[l_g \mapsto \genf])$@)
	while(!formula(@$a^n$@))
		if(@$\mathit{cond}_1$@)
			read inputs
			if (@$\mathit{pc}=1$@)
				@$\mathit{assign}_{1,1}$@
				continue
			...
			if (@$\mathit{pc}=|L|$@)
				@$\mathit{assign}_{1,|L|}$@
				continue
		...
		if(@$\mathit{cond}_m$@)
			read inputs
			if (@$\mathit{pc}=1$@)
				@$\mathit{assign}_{m,1}$@
				continue
			...
			if (@$\mathit{pc}=|L|$@)
				@$\mathit{assign}_{m,|L|}$@
				continue
		...\end{lstlisting}